\documentclass[pdflatex,sn-nature,iicol]{sn-jnl}
\usepackage{graphicx}
\usepackage{amsmath,amssymb}
\unnumbered
\makeatletter %
\renewcommand\subsubsection{\@startsection{subsubsection}{3}{\z@}{-10pt \@plus -4pt \@minus -2pt}{-0.5em}{\reset@font\fontsize{10bp}{12bp}\sffamily\bfseries}}
\makeatother
\expandafter\def\expandafter\abstractfont\expandafter{\abstractfont\unboldmath} %

\begin{document}

\title[SCALAR]{Direct generation of stable catalyst surfaces from target reaction~energetics}
\author[1]{\fnm{Junho} \sur{Yang}}\equalcont{These authors contributed equally to this work.}
\author[1]{\fnm{Sihyun} \sur{Joo}}\equalcont{These authors contributed equally to this work.}
\author[2]{\fnm{Jaejung} \sur{Park}}
\author[2,3]{\fnm{Bumsoo} \sur{Park}}
\author[2]{\fnm{Seungchul} \sur{Lee}}
\author*[1]{\fnm{Yeon Sik} \sur{Jung}}\email{ysjung@kaist.ac.kr}
\author*[1]{\fnm{Ohmin} \sur{Kwon}}\email{omkkfc@kaist.ac.kr}
\author*[1]{\fnm{Donghun} \sur{Kim}}\email{donghun.kim@kaist.ac.kr}
\author*[1]{\fnm{Seungbum} \sur{Hong}}\email{seungbum@kaist.ac.kr}
\affil[1]{\orgdiv{Department of Materials Science and Engineering}, \orgname{Korea Advanced Institute of Science and Technology (KAIST)}, \orgaddress{\city{Daejeon} \postcode{34141}, \country{Republic of Korea}}}
\affil[2]{\orgdiv{Department of Mechanical Engineering}, \orgname{Korea Advanced Institute of Science and Technology (KAIST)}, \orgaddress{\city{Daejeon} \postcode{34141}, \country{Republic of Korea}}}
\affil[3]{\orgdiv{Department of Manufacturing Systems and Design Engineering}, \orgname{Seoul National University of Science and Technology (SeoulTech)}, \orgaddress{\city{Seoul} \postcode{01811}, \country{Republic of Korea}}}
\abstract{Computational catalyst discovery still relies on screening predefined structures. Generative models could accelerate this search by designing catalyst surfaces from target reaction energetics. For multistep reactions, however, a central challenge is to generate surfaces that simultaneously match target free energies for all intermediates while ensuring bulk and surface stability. Here we introduce SCALAR, combining a conditional latent diffusion model trained on 2.36 million surfaces with reinforcement learning to jointly optimize stability and reaction energetics. SCALAR was applied to four electrochemical reactions, including oxygen evolution and reduction. For these two reactions, 61.8\% and 90.2\% of generated surfaces were stable with lower predicted overpotentials than commercial RuO$_2$ and Pt, respectively. Stable surfaces predicted to overcome the 0.37~V scaling limit were up to 200 times as frequent as in training data. SCALAR thus directly generates stable catalyst candidates from target reaction energetics, offering an efficient alternative to screening for practical catalyst discovery.}
\maketitle

\section{Introduction}
A central goal of catalyst design is to control the energetics of chemical reactions by tailoring the atomic structure of catalyst surfaces\cite{norskov2009design}. For multistep reactions, this requires balancing the adsorption energies of multiple intermediates. A surface that binds one intermediate optimally may bind another too strongly or too weakly\cite{norskov2004che}. This trade-off arises in the oxygen evolution reaction (OER) and oxygen reduction reaction (ORR), where the adsorption free energies of OH* and OOH* differ by a nearly constant amount across a wide range of catalysts\cite{man2011oer,viswanathan2012orr}. This scaling relation makes thermodynamic overpotentials below approximately 0.37~V\cite{man2011oer,viswanathan2012orr} difficult to attain, and catalysts that overcome this limit are a major target of electrocatalyst design\cite{perezramirez2019scaling,seh2017review}.

The search for such catalysts must extend beyond bulk composition and crystal structure to encompass surface orientations, terminations and adsorption sites\cite{tran2018activelearning,kim2026catflow}. These structural differences can strongly influence catalytic activity. For example, RuO$_2$ exhibits higher OER activity on its (100) surface than on its (110) surface under alkaline conditions\cite{stoerzinger2014ruo2}, while MoS$_2$ is more active for hydrogen evolution at its edges than on its basal plane\cite{jaramillo2007mos2}. The multitude of possible surface structures and adsorption configurations makes exhaustive screening impractical\cite{greeley2006her,zhong2020co2}. Even OC20, one of the largest catalyst datasets, covers only about 0.07\% of its possible calculations\cite{chanussot2021oc20}.

Generative artificial intelligence could accelerate catalyst discovery by enabling the inverse design of atomic structures from target properties\cite{sanchezlengeling2018,xie2022cdvae}. Models such as MatterGen and Chemeleon generate stable and novel crystals with controlled composition, structure and properties\cite{zeni2025mattergen,park2025chemeleon,park2026chemeleon2}. Extending such capabilities to catalyst surfaces, however, remains challenging. Although generative models for catalysis have recently appeared, existing approaches are largely restricted to adsorbate type\cite{kim2026catflow,mok2024catgpt}, the adsorption energy of a single intermediate\cite{mok2026controllable,song2025magecs} or a fixed surface orientation and bulk structure\cite{wakamiya2026cvae}. For multistep reactions, matching the target adsorption energy of one intermediate does not guarantee a favorable free energy profile for the entire reaction. Catalyst inverse design should therefore aim to shape the full energetics of a reaction by simultaneously controlling the adsorption energies of all relevant intermediates on the same catalyst surface.

\begin{figure*}[!tp]
\centering
\includegraphics[width=180mm]{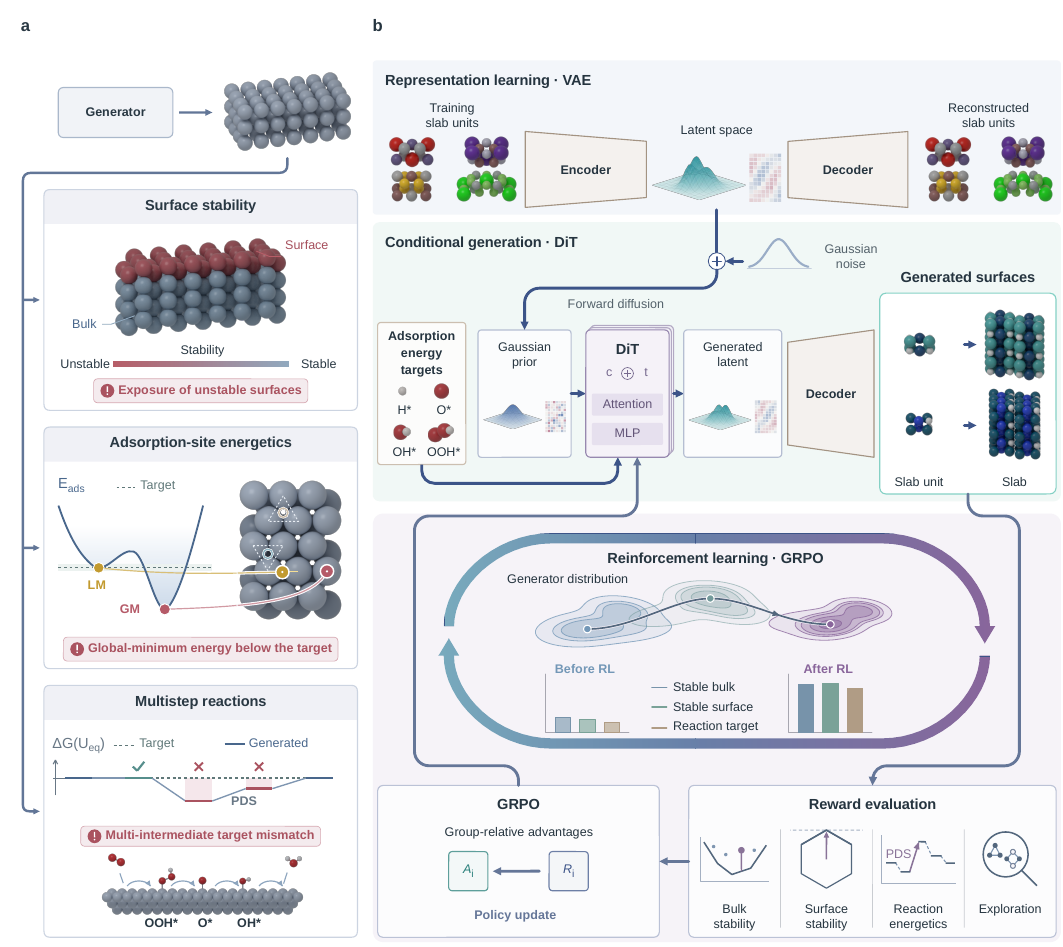}
\caption{\textbf{Requirements for catalyst surface generation and the SCALAR framework.} \textbf{a,} Schematic of the three requirements for a generated catalyst surface. Surface stability: a stable parent bulk can expose an unstable surface. Adsorption-site energetics: a configuration can match the adsorption-energy ($E_{\mathrm{ads}}$) target at a local minimum (LM) while the global minimum (GM) lies below it. Multistep reactions: one surface must satisfy the adsorption-energy targets of all intermediates. $U_{\mathrm{eq}}$ and PDS denote the equilibrium potential and the potential-determining step, respectively. \textbf{b,} Schematic of the SCALAR framework: slab-unit representation learning with a variational autoencoder (VAE), latent generation with a diffusion transformer (DiT) conditioned on adsorption-energy targets $c$, with $t$ the diffusion step, and reinforcement learning (RL), in which rewards $R_i$ for bulk stability, surface stability, reaction energetics and exploration give group-relative advantages $A_i$ for group relative policy optimization (GRPO).}
\label{fig:workflow}
\end{figure*}

Generating catalyst surfaces for such reaction-level design imposes three coupled requirements (Fig.~\ref{fig:workflow}a). First, both the parent bulk and the proposed surface must be stable. A surface generated to match the target may be unstable even when its bulk is stable. Such a surface may be largely or entirely absent at equilibrium, as lower-energy surfaces are preferentially exposed\cite{herring1951surface,koo2023ptbi}. Its predicted activity may therefore bear little relation to the measured activity of the catalyst as a whole. Second, the target adsorption energy must correspond to the most stable binding configuration on the surface\cite{lan2023adsorbml,chen2025adsmt}. A surface may appear to meet the target at a local minimum even though the intermediate preferentially adopts a different configuration with a lower adsorption energy\cite{chanussot2021oc20,lan2023adsorbml}. Third, for a multistep reaction, the generator must produce a single surface that simultaneously satisfies the adsorption-energy targets of all relevant intermediates, instead of generating a separate surface for each intermediate\cite{norskov2004che,man2011oer,kulkarni2018orr}. Inverse design of catalysts at the reaction level therefore calls for a generator that meets all three requirements jointly.

Here we introduce SCALAR (Stable Catalyst generation via Adsorption energy-conditioned LAtent diffusion and Reinforcement learning), a generative framework for the inverse design of stable catalyst surfaces from target reaction energetics (Fig.~\ref{fig:workflow}b). SCALAR combines a conditional latent diffusion model trained on 2.36 million surfaces with reinforcement learning to jointly optimize bulk and surface stability and reaction energetics. We applied SCALAR to four electrochemical reactions, namely the hydrogen evolution reaction (HER), OER and the two- and four-electron oxygen reduction reactions (2e-ORR and 4e-ORR). For OER and 4e-ORR, 61.8\% and 90.2\% of the generated surfaces, respectively, were stable and had lower predicted overpotentials than RuO$_2$(110) and Pt(111). Moreover, 20.6\% and 28.8\% were stable and had predicted overpotentials below 0.37~V\cite{man2011oer,viswanathan2012orr}, corresponding to approximately 200-fold and 150-fold increases over the respective fractions in the SCALAR dataset. SCALAR thus enables targeted exploration of regions of catalyst design space that are sparsely represented in the training data and difficult to access through conventional screening.

\section{Results}
\subsection{SCALAR framework}
The design of SCALAR (Fig.~\ref{fig:workflow}b) addresses the three requirements for a generated catalyst surface (Fig.~\ref{fig:workflow}a). First, each generated surface is assessed for stability at both the bulk and surface levels. Existing crystal generative models measure stability by the bulk energy above hull (bEAH)\cite{zeni2025mattergen,park2026chemeleon2}, the excess energy of a bulk crystal above the convex hull of competing phases. The bEAH, however, characterizes only the bulk crystal and not the surfaces it exposes. This work therefore developed the surface energy above hull (sEAH) on the basis of the Wulff construction\cite{herring1951surface} to evaluate the stability of every surface by the same criterion, even when the surfaces come from different parent bulks. The sEAH is the excess energy of a surface above the lowest energy attainable by competing surfaces of the same parent bulk. A generated surface is considered stable only if it meets both the bulk and surface stability criteria. Second, both the training labels and the generation targets of SCALAR are global-minimum adsorption energies (GMAEs), each the lowest adsorption energy obtained after relaxing multiple initial adsorption configurations placed across the surface. Given a target adsorption energy, SCALAR aims to generate a surface whose GMAE for the specified adsorbate matches that target. Third, SCALAR extends conditional generation from individual adsorption energies to the reaction level. It generates a single surface conditioned jointly on GMAE targets for multiple intermediates of an electrochemical reaction.

To represent catalyst surfaces, this work proposes the slab unit, the smallest vacuum-free periodic unit that specifies its orientation and termination. Each slab unit thus represents exactly one surface, which allows its sEAH and GMAEs to serve as training labels and generation targets. The slab unit can be tiled to construct the full slab for adsorption calculations. It is itself a periodic crystal that maps back to its parent bulk, so its bEAH can be calculated directly. The same parent bulk provides the competing surfaces, other terminations and orientations, used to calculate the sEAH. Compared with the full slab, the slab unit contains far fewer atoms (Supplementary Fig.~1a) and therefore fewer variables to generate, without losing any structural information about the surface. This reduces the cost of self-attention, which grows quadratically with the number of atoms\cite{vaswani2017transformer}, and removes the need to enforce translational periodicity between replicated units. The compact representation also facilitates the generation of stable surfaces, as the probability of obtaining a stable structure decreases with increasing system size (Supplementary Fig.~1b).

SCALAR uses a conditional latent diffusion model to generate slab units (Fig.~\ref{fig:workflow}b)\cite{rombach2022ldm}. A variational autoencoder (VAE)\cite{kingma2014vae} encodes each slab unit into continuous, atom-wise latent representations and decodes them back into a slab unit. In this latent space, a diffusion transformer (DiT)\cite{peebles2023dit} generates new representations conditioned on GMAE targets for one or more intermediates through classifier-free guidance (CFG)\cite{ho2022cfg}. Bulk and surface stability, the space group of the parent bulk and the element set can also be specified as conditions, individually or jointly (Supplementary Fig.~2). This conditional model is referred to as base SCALAR.

To improve the generated surfaces, the diffusion model was further trained by reinforcement learning (RL) with group relative policy optimization (GRPO; Fig.~\ref{fig:workflow}b)\cite{shao2024grpo}. The reward comprises terms for bulk and surface stability, low thermodynamic overpotential and the exploration of novel and diverse structures. To reduce the cost of evaluating competing surfaces and adsorption configurations during RL, surrogate models were trained to predict the GMAEs and the reference surface energy used to calculate the sEAH. The surrogates reproduced the calculated GMAEs and reference surface energies on both the SCALAR dataset and generated surfaces (Supplementary Fig.~3) and reduced the evaluation time per RL loop from up to 15~GPU~h to about 1~s. Two RL-trained variants were derived from base SCALAR (Supplementary Fig.~4a,b). Stability-tuned SCALAR was trained with stability and exploration rewards, and like base SCALAR, it can accept multiple conditions through CFG. Reaction-tuned SCALAR, by comparison, was fine-tuned for each target reaction on stable, low-overpotential surfaces from the SCALAR dataset, followed by RL for stability and then for low overpotential. During RL, the model improves its samples in data-sparse, low-overpotential regions through its own exploration. The following sections use stability-tuned SCALAR to examine stability and adsorption-energy control, and reaction-tuned SCALAR to design catalysts for specific reactions.

\subsection{Dataset construction}
\begin{figure*}[!tp]
\centering
\includegraphics[width=180mm]{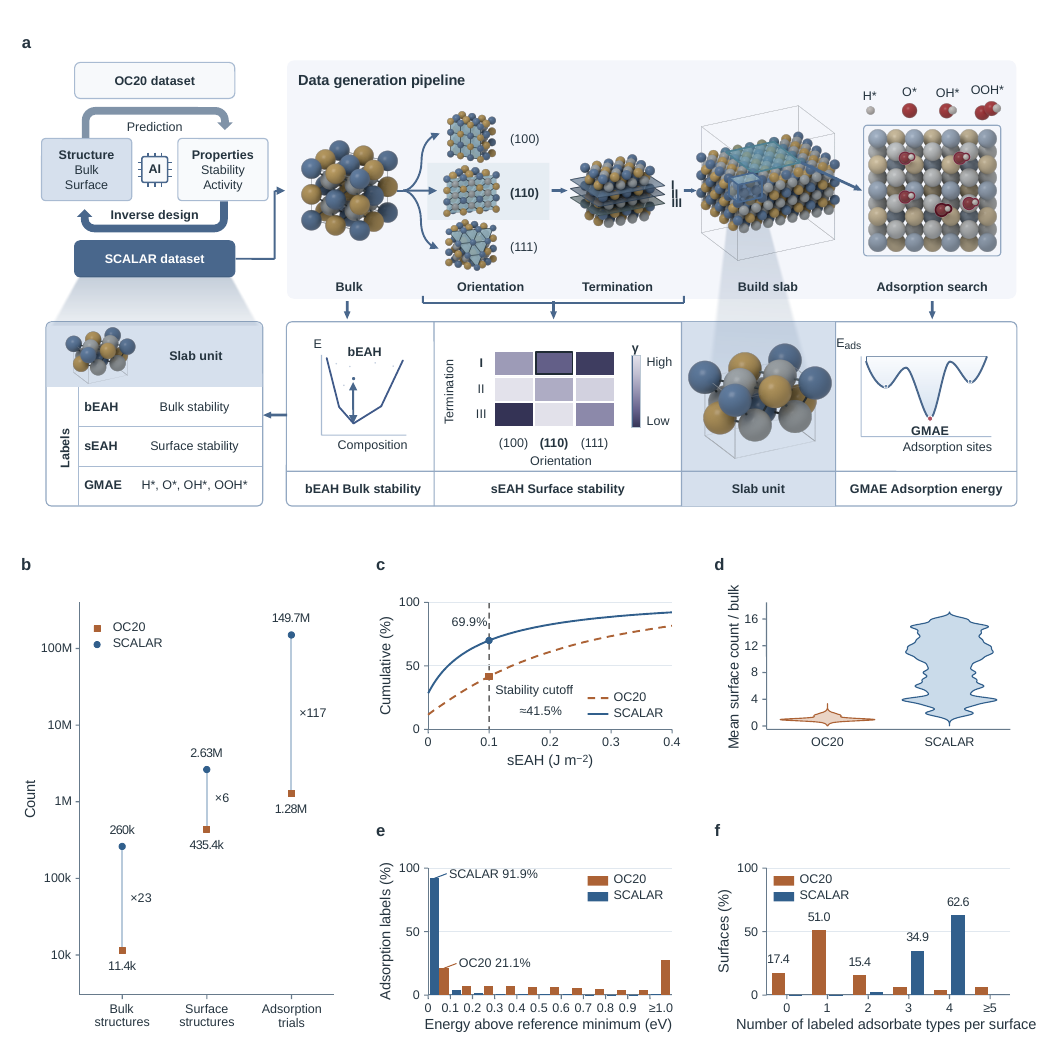}
\caption{\textbf{Construction and coverage of the SCALAR surface dataset.} \textbf{a,} Left, schematic of property prediction and inverse design. Right, schematic workflow for generating the SCALAR dataset, in which each slab unit is labeled with bEAH, sEAH and GMAEs. \textbf{b,} Number of bulk structures, surfaces and adsorption trials in OC20 and the SCALAR dataset, with their ratios ($\times$). \textbf{c,} Cumulative distributions of sEAH, with the gray dashed line marking the sEAH threshold of 0.1~J~m$^{-2}$. \textbf{d,} Distributions of the number of labeled surfaces per bulk, averaged over adsorbates. \textbf{e,} Energy difference between each adsorption label and the reference minimum of the same surface--adsorbate pair, taken from a search of about 100 configurations (OC20-Dense for OC20), for 805 OC20 and 3,522 SCALAR labels. \textbf{f,} Fractions of surfaces grouped by the number of labeled adsorbate types.}
\label{fig:dataset}
\end{figure*}

Training SCALAR required a dataset that satisfies the three requirements for a generated catalyst surface (Fig.~\ref{fig:workflow}a). Existing catalyst datasets such as OC20 were developed for the forward direction, predicting energies and forces from structures (Fig.~\ref{fig:dataset}a, left)\cite{chanussot2021oc20}. In OC20, each surface--adsorbate pair is labeled with the adsorption energy of a single relaxation from a randomly chosen site\cite{chanussot2021oc20}. This label, which characterizes one configuration rather than the surface, is adequate for energy prediction but insufficient for inverse design. The SCALAR dataset was therefore built from scratch in three stages (Fig.~\ref{fig:dataset}a, right). First, bulk structures were labeled with bEAH. Second, their surfaces were enumerated across orientations and terminations, and each surface was labeled with sEAH. Third, multiple initial adsorption configurations of H*, O*, OH* and OOH* were relaxed on each surface to cover the key intermediates in HER, OER, 2e-ORR and 4e-ORR, and the lowest adsorption energy among them was taken as the GMAE of each adsorbate.

Bulk structures were drawn from LeMat-Bulk\cite{siron2025lemat} and filtered by cell size, cell geometry, thermodynamic stability and metallicity (Supplementary Fig.~5a). The resulting dataset contains about 260,000 bulk structures, 2.63 million surfaces and 149.7 million adsorption trials (Fig.~\ref{fig:dataset}b). The surface and adsorption calculations required about $7.4\times10^{9}$ energy and force evaluations, equivalent to 28 times the number of density functional theory (DFT) single-point evaluations reported in the original OC20 study\cite{chanussot2021oc20}. To make this search computationally tractable, all labels were calculated with SevenNet-Omni\cite{kim2026sevennetomni}, a universal machine-learning interatomic potential (MLIP) trained jointly on DFT datasets spanning inorganic crystals, catalyst surfaces, molecules and metal-organic frameworks. Its training data include OC20 for metal catalysts and OC22 for oxide catalysts\cite{chanussot2021oc20,kim2026sevennetomni,tran2023oc22}. Surface and adsorption energies were calculated with its oc20 channel, which is trained on RPBE energies and forces for surface--adsorbate configurations. Across 10,000 surface--adsorbate pairs sampled from the SCALAR dataset (Supplementary Fig.~6a), the adsorption energies had a mean absolute error (MAE) of 0.067~eV relative to DFT single-point calculations at the same geometries. In a separate comparison on structures sampled from the relaxation trajectories, the MAEs were 0.0058~eV~atom$^{-1}$ for total energies and 0.047~eV~\AA{}$^{-1}$ for force components (Supplementary Fig.~6b,c). These comparisons show that SevenNet-Omni is sufficiently accurate to construct adsorption-energy labels at this scale.

To help SCALAR learn how adsorption energies vary across surfaces of the same parent crystal, up to eight orientations and two terminations per orientation were sampled for each bulk structure, in order of increasing surface energy. As a result, 69.9\% of SCALAR surfaces met the surface stability criterion (sEAH $<$ 0.1~J~m$^{-2}$), compared with 41.5\% of OC20 surfaces (Fig.~\ref{fig:dataset}c). For a given parent bulk and adsorbate, SCALAR provides adsorption-energy labels for an average of 9.10 distinct surfaces, compared with 1.12 in OC20 (Fig.~\ref{fig:dataset}d). A generator trained on one surface per bulk cannot directly compare different surfaces of the same material, making it difficult to isolate the effects of surface structure on adsorption energy. In contrast, the SCALAR dataset captures how adsorption energy varies across surfaces of the same parent bulk, so the generator can learn how surface features such as local coordination and composition influence adsorption energy.

To assess how well these labels capture the lowest adsorption energies, they were compared with reference minima from expanded searches of about 100 configurations per surface--adsorbate pair, with OC20-Dense providing the reference minima for OC20\cite{lan2023adsorbml}. Among the sampled labels, 91.9\% in SCALAR and 21.1\% in OC20 were within 0.1~eV of their reference minima (Fig.~\ref{fig:dataset}e). To examine how well the dataset supports joint targets across multiple intermediates, the number of adsorbate types labeled on each surface was counted. Labels for at least three adsorbates were available on 97.6\% of SCALAR surfaces and 16.2\% of OC20 surfaces (Fig.~\ref{fig:dataset}f). This broader coverage allows the model to learn which combinations of adsorption energies occur on a single surface, enabling reaction-level generation.

\subsection{Stable slab generation}
\begin{figure*}[!tp]
\centering
\includegraphics[width=180mm]{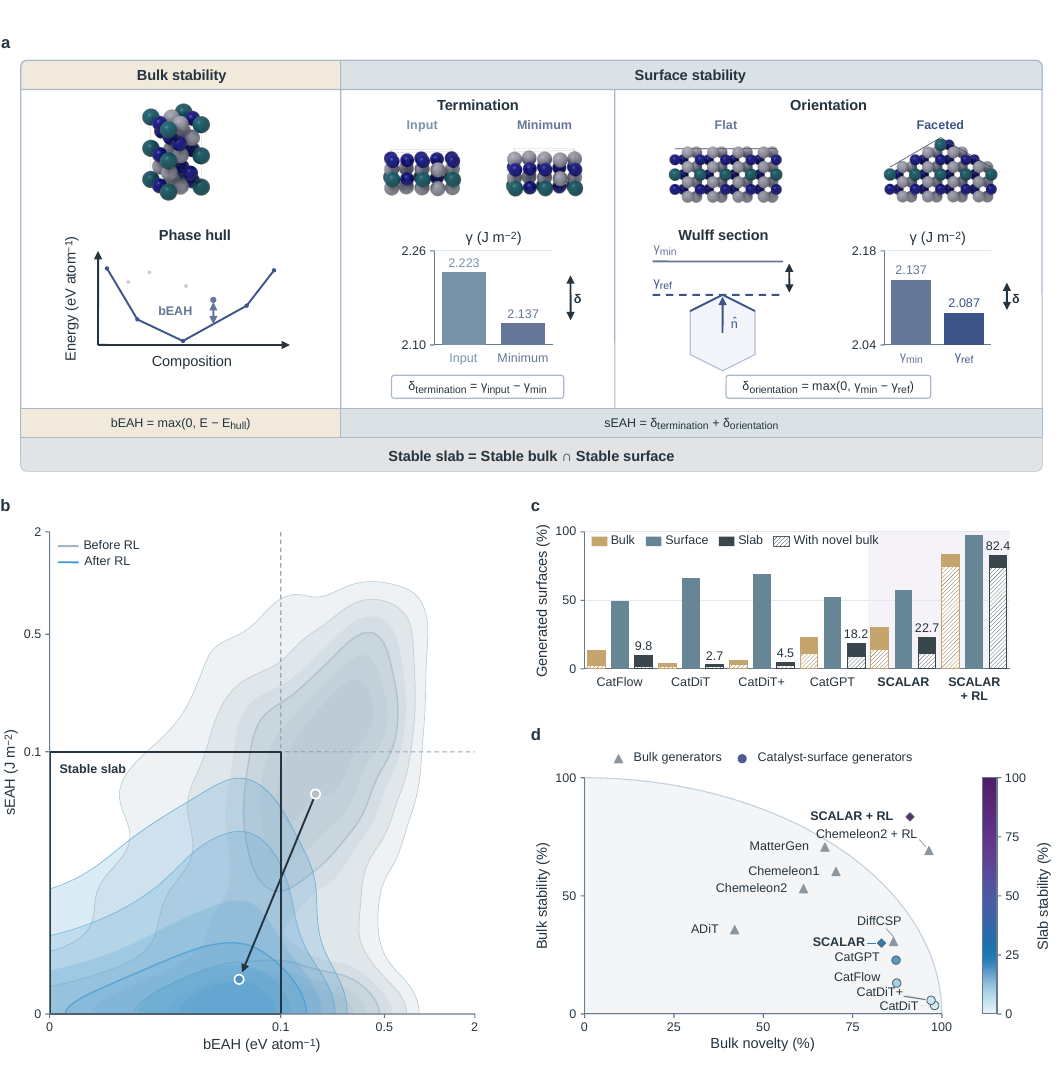}
\caption{\textbf{Bulk and surface stability of generated surfaces.} \textbf{a,} Schematic definitions of bEAH and sEAH. Stable slabs are defined in this work by both bEAH $<$ 0.1~eV~atom$^{-1}$ and sEAH $<$ 0.1~J~m$^{-2}$. \textbf{b,} Joint distributions of bEAH and sEAH for 1,000 surfaces from unconditional generation with base SCALAR (before RL) and stability-tuned SCALAR (after RL). Circles mark the medians, and the arrow connects them. \textbf{c,} Bulk, surface and slab stability pass rates of six catalyst-surface generators, including base SCALAR (SCALAR) and stability-tuned SCALAR (SCALAR + RL). \textbf{d,} Bulk stability against novelty of the parent bulk for six bulk-crystal generators and the six catalyst-surface generators. Each model in \textbf{c} and \textbf{d} generated 1,000 structures.}
\label{fig:stability}
\end{figure*}

Each generated surface was evaluated for stability at two levels, using the bEAH of its parent bulk and the sEAH of its exposed surface (Fig.~\ref{fig:stability}a). The sEAH is defined as the excess energy per unit projected area relative to the lowest energy attainable for the same parent bulk through a change in termination, faceting, or both. The sEAH is the sum of a termination term and an orientation term. The termination term measures the excess of the surface energy ($\gamma$) over the lowest surface energy among terminations of the same orientation ($\gamma_{\min}$). The orientation term measures the excess of $\gamma_{\min}$ over the Wulff reference energy ($\gamma_{\mathrm{ref}}$), the lowest energy attainable by faceting into other orientations. The Wulff construction provides a geometric interpretation of this energy difference. Each orientation is represented by a plane at a distance $\gamma_{\min}$ from the center, and $\gamma_{\mathrm{ref}}$ is the distance to the parallel plane tangent to the Wulff shape of the remaining orientations. The orientation term is therefore the distance by which the plane of the given orientation lies outside this shape\cite{herring1951surface}. The resulting sEAH is then used alongside bEAH to assess slab stability. A generated surface is classified as a stable slab when its bEAH is below 0.1~eV~atom$^{-1}$ and its sEAH is below 0.1~J~m$^{-2}$.

To examine the effect of RL on stability, base SCALAR and stability-tuned SCALAR each generated 1,000 surfaces without conditioning. RL shifted the joint distribution of bEAH and sEAH toward lower values, concentrating more surfaces in the stable-slab region (Fig.~\ref{fig:stability}b). The fraction of surfaces meeting the bulk criterion increased from 29.9\% to 83.4\%, and that meeting the surface criterion from 57.5\% to 97.7\%, so the stable-slab fraction rose from 22.7\% to 82.4\% (Fig.~\ref{fig:stability}c). This increase held across all slab-unit sizes, including larger units, which had lower stable-slab fractions before RL (Supplementary Fig.~1b).

The de novo generation quality of base and stability-tuned SCALAR was benchmarked against recently published generative models, six bulk-crystal generators\cite{jiao2023diffcsp,zeni2025mattergen,park2025chemeleon,park2026chemeleon2,joshi2025adit} and four catalyst-surface generators\cite{kim2026catflow,mok2024catgpt,doo2026catdit}, with 1,000 structures per model (Fig.~\ref{fig:stability}d and Supplementary Table~1). Bulk stability was evaluated on the generated crystals for bulk-crystal generators and on the parent bulks recovered from the generated slabs for catalyst-surface generators. Bulk novelty was assessed relative to each model's own training data. Stability-tuned SCALAR had the highest fraction of structures meeting the bulk stability criterion among the models tested, with a bulk novelty of 91.1\% (Fig.~\ref{fig:stability}d). For catalyst-surface generators, surface stability and the fraction of slabs meeting both criteria were also evaluated (Fig.~\ref{fig:stability}c). Even before stability tuning, base SCALAR achieved a higher stable-slab fraction than any of the four competing catalyst-surface generators. Stability tuning further increased this fraction to 82.4\%, more than four times the highest value among those generators. It also increased the fraction of generated slabs that were stable and had a novel parent bulk (Fig.~\ref{fig:stability}c). As a result, stability-tuned SCALAR can propose predominantly stable and novel surfaces as candidates for experimental validation without post-generation screening.

\subsection{Surface generation conditioned on adsorption energies}
\begin{figure*}[!tp]
\centering
\includegraphics[width=180mm]{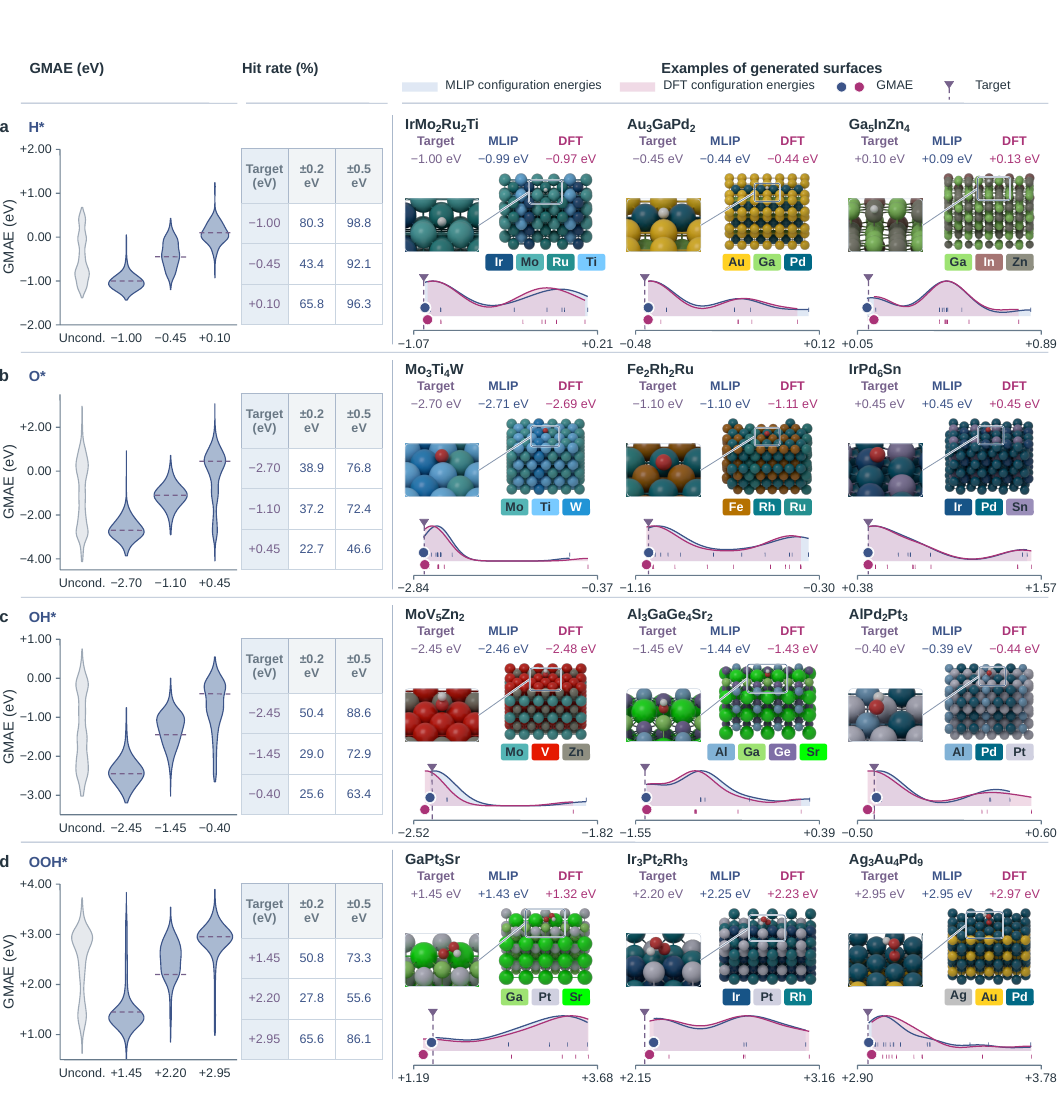}
\caption{\textbf{Global-minimum adsorption-energy control in conditional surface generation.} \textbf{a--d,} H* (\textbf{a}), O* (\textbf{b}), OH* (\textbf{c}) and OOH* (\textbf{d}), with 1,000 surfaces generated by stability-tuned SCALAR per target GMAE. Left, GMAE distributions for unconditional and conditioned generation, with the target values (dashed lines). Center, hit rates within $\pm$0.2 and $\pm$0.5~eV of each target. Right, examples of generated surfaces with reduced compositions absent from the SCALAR dataset and enlarged views of their global-minimum configurations. Below each example, MLIP adsorption energies and DFT single-point adsorption energies of the same valid configurations, in which the adsorbate remained intact and bound, out of up to 10, 16, 10 and 30 initial configurations. Ticks mark individual configurations.}
\label{fig:adsorption}
\end{figure*}

To test whether SCALAR could generate surfaces whose GMAEs match specified adsorption-energy targets, three targets were selected for each of the four adsorbates across its GMAE distribution in the dataset, and 1,000 surfaces were generated per target (Fig.~\ref{fig:adsorption}a--d). During sampling, CFG was applied to stability-tuned SCALAR with the target GMAE of one adsorbate as the only condition. The same adsorption-configuration search used to construct the dataset was then applied to each generated surface to determine how closely its GMAE matched the specified target.

Across all four adsorbates, the GMAE distributions of the generated surfaces shifted with the specified targets (Fig.~\ref{fig:adsorption}a--d, left). Averaged over the 12 targets, 76.9\% of surfaces generated with CFG had GMAEs within $\pm$0.5~eV of the target and 44.8\% within $\pm$0.2~eV, compared with 31.3\% and 14.6\% under unconditional generation (Fig.~\ref{fig:adsorption}a--d, center, and Supplementary Fig.~7a,b). With CFG, 59.8\% of the surfaces generated by stability-tuned SCALAR met both stability criteria and had GMAEs within the wider range, compared with 17.2\% for base SCALAR (Supplementary Fig.~7c). Stability tuning thus more than tripled the fraction of surfaces that were both stable and within the target range.

The twelve examples, all with reduced compositions absent from the SCALAR dataset, illustrate GMAE target control on individual surfaces (Fig.~\ref{fig:adsorption}a--d, right). Although adsorption energies varied widely among configurations on a single surface, the lowest value identified in the search was close to the target for every surface. The MLIP energies used in this search were validated by DFT calculations on the same configurations. The DFT adsorption energies were in close agreement with the corresponding MLIP values, and the lowest DFT adsorption energy on each surface was also close to the target. These results show that SCALAR can generate surfaces whose global-minimum adsorption energies closely match the specified targets.

\begin{figure*}[!tp]
\centering
\includegraphics[width=180mm]{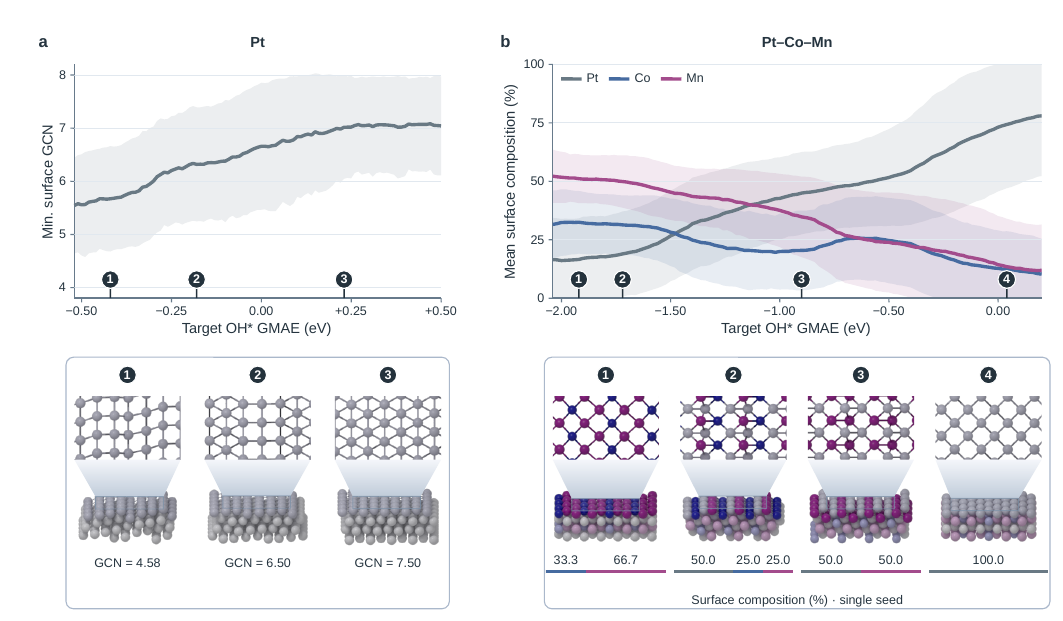}
\caption{\textbf{Learned structural and compositional responses to adsorption-energy conditioning.} Surfaces generated with stability-tuned SCALAR for a fixed element set while varying only the requested OH* GMAE target. Surface atoms are those first touched by a 1.0~\AA{} probe descending onto atoms of covalent radii. \textbf{a,} Minimum generalized coordination number (GCN) among surface atoms for Pt, where the GCN of an atom is the sum of the coordination numbers of its neighbors divided by 12, the bulk coordination number of an fcc metal. \textbf{b,} Fraction of surface atoms of each element for Pt--Co--Mn. Lines show means and shading $\pm$1 standard deviation across 512 (\textbf{a}) and 1,024 (\textbf{b}) seeds. Below, top and side views of surfaces generated from one seed at the numbered targets, with their minimum GCN (\textbf{a}) and surface composition (\textbf{b}).}
\label{fig:response}
\end{figure*}

To identify which surface features respond to adsorption-energy conditioning, only the target GMAE for OH* was varied for each sampling seed, while the element set, atom count and initial noise were held fixed. The generated surfaces showed systematic changes in surface coordination and composition as the target varied (Fig.~\ref{fig:response}). For Pt, the minimum generalized coordination number (GCN)\cite{callevallejo2014gcn,callevallejo2015gcn} among surface atoms, averaged across sampling seeds, increased from 5.54 to 7.04 as the target shifted toward weaker OH* binding (Fig.~\ref{fig:response}a). For Pt--Co--Mn, the mean surface composition shifted toward Pt, with its fraction increasing from 16.4\% to 77.9\% and the Co and Mn fractions decreasing (Fig.~\ref{fig:response}b). Both trends are consistent with the d-band model, which links weaker adsorbate binding to a lower d-band center relative to the Fermi level, a shift associated with higher coordination and greater d-band filling\cite{callevallejo2014gcn,norskov2011dft}. Similar responses were observed for Ir, Cu and Ni, and similar shifts in surface composition were observed in three other ternary systems (Supplementary Fig.~8). These systematic responses suggest that SCALAR has learned physically meaningful relationships between adsorption energy and surface structure and composition.

\subsection{Reaction-level generation of stable catalyst surfaces}
\begin{figure*}[!tp]
\centering
\includegraphics[width=180mm]{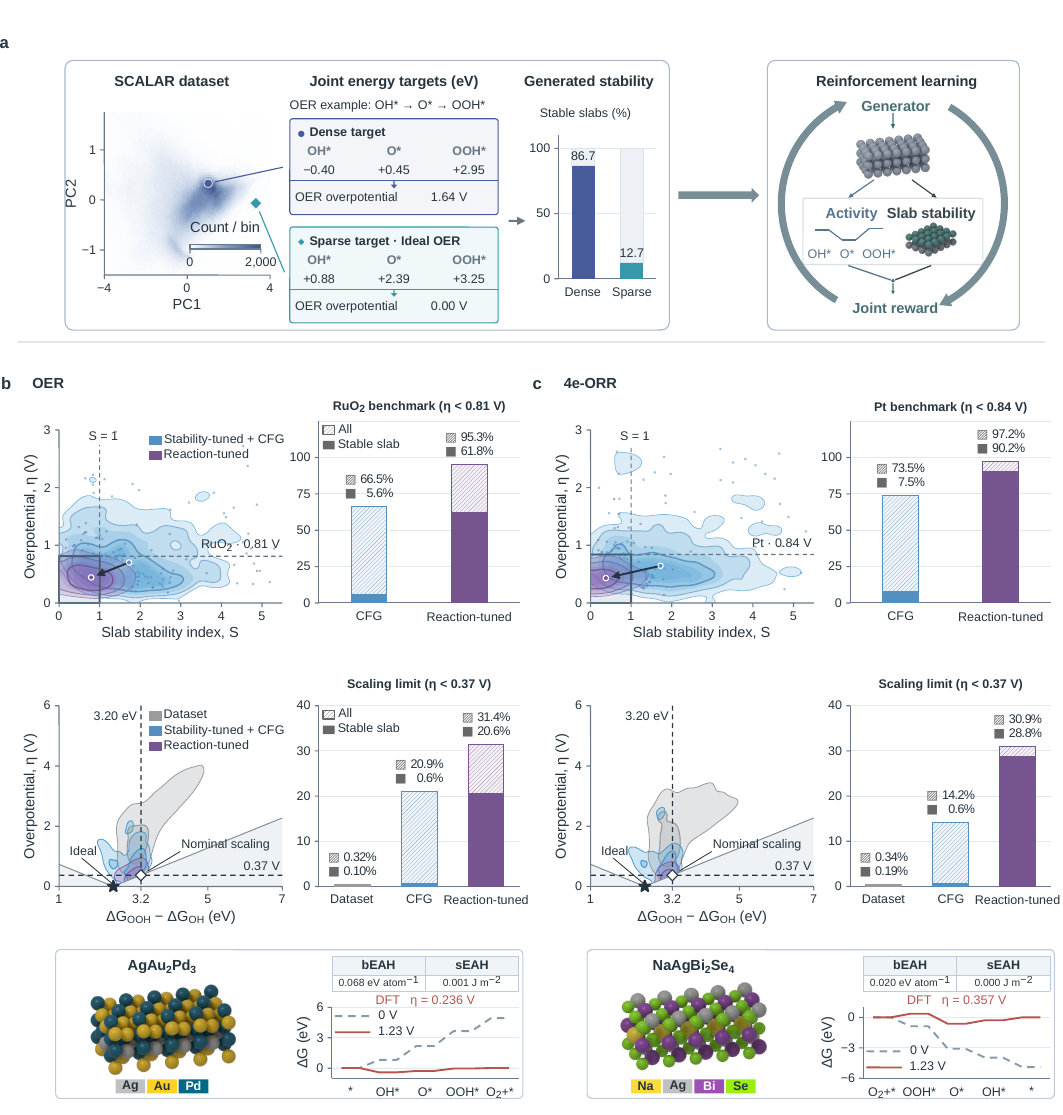}
\caption{\textbf{Reaction-level generation of stable, low-overpotential OER and 4e-ORR surfaces.} \textbf{a,} Left, principal-component (PC) map of the O*, OH* and OOH* GMAEs of 1,480,651 training surfaces, with the dense and sparse OER targets and the stable-slab fractions among 1,000 surfaces generated by stability-tuned SCALAR with CFG toward each target. Right, schematic of the RL loop with a joint reward for activity and slab stability. \textbf{b,c,} OER (\textbf{b}) and 4e-ORR (\textbf{c}) for 1,000 surfaces each from stability-tuned SCALAR with CFG toward the ideal target and from unconditional reaction-tuned SCALAR. Top left, thermodynamic overpotential $\eta$, computed from MLIP GMAEs, against the slab stability index $S$, which is below 1 for stable slabs. The arrow shows the shift of the median, and the box marks stable slabs with $\eta$ below the benchmark. Top right, percentages of surfaces with $\eta$ below that of RuO$_2$(110) or Pt(111) (hatched) and of those that are also stable slabs (solid). Middle left, $\eta$ against the free-energy gap $\Delta G_{\mathrm{OOH}}-\Delta G_{\mathrm{OH}}$ for stable surfaces in the SCALAR dataset and from both models. The star marks the ideal gap of 2.46~eV and the diamond the nominal scaling gap of 3.20~eV, which sets the scaling limit of 0.37~V. Shading marks $\eta$ values that no surface can reach at a given gap. Middle right, percentages as in the top right for the scaling limit. Bottom, an example of a stable surface from reaction-tuned SCALAR and its free-energy diagram at 0~V and 1.23~V, from DFT single-point calculations at the MLIP-relaxed geometries.}
\label{fig:reaction}
\end{figure*}

Reaction-level inverse design of a multistep reaction requires generating stable surfaces while targeting the adsorption energies of multiple intermediates simultaneously. In OER and 4e-ORR, the adsorption energies of O*, OH* and OOH* on the same surface jointly determine the thermodynamic overpotential $\eta$, which was computed with the computational hydrogen electrode\cite{norskov2004che,man2011oer,kulkarni2018orr}. Whether this requirement can be met was tested for OER by guiding stability-tuned SCALAR with CFG toward two sets of GMAE targets for these intermediates. The dense target was selected from a densely populated region of the training distribution and corresponded to $\eta$ = 1.64~V, whereas the sparse target lay in a sparsely populated region and corresponded to the ideal OER energetics at $\eta$ = 0~V (Fig.~\ref{fig:reaction}a and Supplementary Fig.~9b). For the dense target, 92.6\% of generated surfaces had all three GMAEs within $\pm$0.5~eV of their respective targets, and 86.7\% met both bulk and surface stability criteria (Fig.~\ref{fig:reaction}a and Supplementary Fig.~10). For the sparse target, the GMAEs also shifted toward the targets, but these fractions decreased to 26.0\% and 12.7\%, respectively. In both cases, SCALAR generated stable surfaces that simultaneously matched multiple adsorption-energy targets, demonstrating the feasibility of joint control. However, the low yield of such surfaces at the sparse target motivated reaction-specific tuning.

Reaction-tuned SCALAR is a variant of base SCALAR trained for a specific catalytic reaction to generate stable surfaces with low predicted thermodynamic overpotentials (Fig.~\ref{fig:reaction}a, right). Instead of setting a target for each intermediate, this training lowers the overpotential itself, which reflects the adsorption energies of all intermediates together. Reaction-specific tuning first fine-tunes the base model on examples from the SCALAR dataset that met both stability criteria and had low predicted overpotentials for the target reaction. RL follows in two separate stages, the first rewarding slab stability and the second adding a reward for low thermodynamic overpotential, as combining both rewards in a single stage yielded fewer stable surfaces without lowering the overpotential (Supplementary Fig.~4c). For OER and 4e-ORR, 1,000 surfaces sampled from reaction-tuned SCALAR were compared with 1,000 surfaces generated by stability-tuned SCALAR with CFG toward the reaction's ideal GMAE targets, which lie in a sparsely populated region of the training distribution (Fig.~\ref{fig:reaction}b,c).

To evaluate the activity of the generated surfaces against the commercial benchmark catalysts for these reactions, the overpotentials of RuO$_2$(110) for OER and Pt(111) for 4e-ORR were calculated with the same protocol, yielding thresholds of 0.81 and 0.84~V (Supplementary Fig.~11). Although 66.5\% and 73.5\% of CFG-guided surfaces had predicted overpotentials below the respective thresholds for OER and 4e-ORR (Fig.~\ref{fig:reaction}b,c, top), only 12.7\% were stable (Fig.~\ref{fig:reaction}a). Consequently, only 5.6\% of the surfaces generated for OER and 7.5\% of those generated for 4e-ORR met both criteria. With reaction-tuned SCALAR, these fractions rose to 61.8\% and 90.2\%, respectively (Fig.~\ref{fig:reaction}b,c, top). Reaction-specific tuning thus increased the yield of stable surfaces with predicted overpotentials below the commercial benchmarks by roughly an order of magnitude for both reactions.

Adsorption-energy scaling relations define a stricter threshold than the commercial benchmark catalysts. On most surfaces, the scaling relation between OH* and OOH* ties their free energies together with a gap of about 3.2~eV\cite{man2011oer,viswanathan2012orr}, because the two intermediates adsorb in similar oxygen-bound configurations. This long-standing scaling limit places the thermodynamic overpotential of both reactions near 0.37~V at best\cite{man2011oer,viswanathan2012orr}, and efforts to overcome it have sought to make the binding environment of the adsorbates more complex, so that OH* and OOH* are stabilized differently\cite{man2011oer,kulkarni2018orr}. Only 0.10\% and 0.19\% of the surfaces in the SCALAR dataset were stable and had predicted overpotentials below this scaling limit for OER and 4e-ORR, respectively (Fig.~\ref{fig:reaction}b,c, middle). For OER, 20.9\% of the CFG-guided surfaces had predicted overpotentials below this limit, but only 0.6\% were both below the limit and stable. For 4e-ORR, the corresponding fractions were 14.2\% and 0.6\%. Reaction-tuned SCALAR generated surfaces that both met the bulk and surface stability criteria and had predicted overpotentials below this limit in 20.6\% of samples for OER and 28.8\% for 4e-ORR, about 200 and 150 times the corresponding fractions in the SCALAR dataset, which implies that such candidates can be found about two orders of magnitude more efficiently than by screening existing structures. Examples of the generated stable surfaces include AgAu$_2$Pd$_3$ for OER and NaAgBi$_2$Se$_4$ for 4e-ORR, with DFT-calculated overpotentials of 0.236 and 0.357~V, respectively (Fig.~\ref{fig:reaction}b,c, bottom). Reaction-specific tuning thus generates stable catalyst candidates from the full energetics of a multistep reaction, even in sparse regions of adsorption-energy space that the training data offered few opportunities to explore.

\section{Discussion}
Reaction-tuned SCALAR generated stable surfaces with low predicted thermodynamic overpotentials for OER and 4e-ORR (Fig.~\ref{fig:reaction}b,c), a result also obtained for HER and 2e-ORR (Supplementary Fig.~12). Catalytic activity also depends on the barriers to individual reaction steps\cite{hansen2014kinetics}, raising the question of whether low $\eta$ coincides with low barriers. Across the four reactions examined here, the answer depended on whether a key step involved bond formation or bond cleavage. The Tafel step in HER forms an H--H bond\cite{skulason2010hydrogen,huang2024edge}, whereas OH* dehydrogenation in OER cleaves an O--H bond\cite{man2011oer,fortunelli2015solvent,lin2026dehydrogenation}. The same contrast arises in oxygen reduction, where the two pathways share a common intermediate. OOH* can form an O--H bond to yield H$_2$O$_2$ in 2e-ORR\cite{hansen2014kinetics,siahrostami2013h2o2,diesen2025selectivity} or undergo O--O bond cleavage in 4e-ORR\cite{hansen2014kinetics,diesen2025selectivity}. For each of these four steps, MLIP-based nudged elastic band (NEB) calculations\cite{henkelman2000tangent} provided barrier estimates for 500 training surfaces sampled across a range of binding strengths. In HER and 2e-ORR, median $\eta$ and the median barrier to bond formation generally decreased together as the thermodynamic optimum was approached from the strong-binding side. Near the thermodynamic optimum, the median barriers were already substantially lower than those in the strong-binding regime for both reactions. Beyond the optimum, median $\eta$ increased again, whereas the median barriers remained relatively low (Supplementary Fig.~13a--d). These trends suggest that rewarding low $\eta$ in SCALAR may also favor surfaces with relatively low barriers to H$_2$ and H$_2$O$_2$ formation.

For OER and 4e-ORR, the median $\eta$ likewise decreased as OH* binding weakened toward the thermodynamic optimum. Over the same range, however, the median barriers to OH* dehydrogenation in OER and OOH* dissociation in 4e-ORR generally increased (Supplementary Fig.~14a--d). The trends across the training surfaces suggest that low $\eta$ can coexist with substantial barriers to bond cleavage in both OER and 4e-ORR. Even within the OH* binding range with the lowest median $\eta$, the barriers to bond cleavage varied substantially across surfaces. For these reactions, extending the reward to favor low bond-cleavage barriers alongside low $\eta$ could further improve SCALAR's ability to identify candidates with high catalytic activity under operating conditions.

For OER, a further limitation is that SCALAR currently covers only metallic surfaces, which can oxidize under operating conditions\cite{seh2017review,zhao2024facets}. Such oxidation may alter the structure and adsorption energetics of the active sites, limiting the relevance of the predicted overpotentials to actual operating conditions. Extending the training data to metal oxides would allow SCALAR to cover a major class of OER catalysts\cite{seh2017review}. Nevertheless, several strategies have been developed to improve the oxidation resistance of OER catalysts\cite{wang2026agruir,yao2019strain,zheng2023irsn}. For example, adding Ag to RuIr reduced the alloy's oxophilicity, weakening O* binding at the surface and suppressing oxygen incorporation into the metal lattice\cite{wang2026agruir}. In this context, the OER surfaces generated by reaction-tuned SCALAR were enriched in weak-binding elements relative to those in the SCALAR dataset (Supplementary Fig.~15d). This enrichment suggests that some low-$\eta$ OER candidates generated by SCALAR may also exhibit enhanced oxidation resistance under operating conditions, although this possibility remains to be experimentally validated.

In summary, SCALAR is the first generative model to use the adsorption energies of all relevant intermediates in a multistep reaction as joint conditions for generating catalyst surfaces that are stable at both the bulk and surface levels. For OER and 4e-ORR, reaction-specific tuning with RL outperformed CFG in simultaneously achieving bulk and surface stability and predicted overpotentials below the 0.37~V scaling limit (Fig.~\ref{fig:reaction}b,c). These surfaces exhibited combinations of intermediate energies rarely observed in the training data. SCALAR thus offers an effective alternative to the screening approaches conventionally used in catalyst discovery. This approach could be extended to reactions with more intermediates and branching pathways. In such reactions, activity and selectivity can depend on both intermediate energies and the kinetic barriers of competing steps\cite{hansen2014kinetics,diesen2025selectivity}. Incorporating these barriers into the reward would require estimates fast enough for policy optimization. The reward could also account for oxidation stability, adsorbate coverage, solvent effects and applied potential to better reflect catalytic performance and durability under operating conditions. Coupling SCALAR with a model of bulk synthesizability\cite{jang2020synthesizability} could help prioritize candidates for experimental validation. Ultimately, integrating SCALAR with self-driving laboratories\cite{abolhasani2023sdl} could enable closed-loop catalyst discovery, in which experimentally measured activity and stability serve as rewards to guide subsequent rounds of catalyst generation.

\section{Methods}

\subsection{Dataset construction}

\subsubsection{Bulk selection}
Bulk structures were taken from the compatible-PBE subset of LeMat-Bulk\cite{siron2025lemat}, which collects Materials Project, Alexandria and OQMD calculations\cite{siron2025lemat,jain2013mp,schmidt2023alexandria,saal2013oqmd}. Only metallic structures within the 55-element chemical space of OC20\cite{chanussot2021oc20} were considered. Eligible structures had at most 20 atoms per primitive cell and energies no more than 0.1~eV~atom$^{-1}$ above the convex hull. Bounds on packing density and lattice aspect ratio excluded sparse or highly anisotropic cells (Supplementary Fig.~5a).

\subsubsection{Surface enumeration}
For each symmetry-distinct orientation with $|h|,|k|,|l|\leq 2$, terminations were generated by cutting between adjacent atomic layers parallel to $(hkl)$\cite{sun2013slabs}. Each slab unit $\mathcal{M}$ is the minimal periodic structure specifying the orientation and termination.

Surface energies were calculated for all terminations before excluding slab units with more than 20 atoms. Up to eight orientations per bulk and two terminations per orientation were selected in order of increasing surface energy. Each selected slab unit was repeated to give two in-plane lattice vectors of at least 8~\AA{} each and a slab thickness of at least 10~\AA{}, with 15~\AA{} of vacuum (Supplementary Fig.~16).

The percentage of the 2.63 million surfaces that contain each element was calculated and shown on the periodic table (Supplementary Fig.~9a).

\subsubsection{Adsorption configuration search}
Searches on each slab started from up to 10, 16, 10 and 30 configurations of H*, O*, OH* and OOH*, respectively, based on convergence tests with up to 100 configurations (Supplementary Fig.~5b). Half were placed at top, bridge and hollow sites\cite{ong2013pymatgen,montoya2017adsorption} and half at random surface positions. All configurations were relaxed with the BFGS optimizer until the maximum force fell below 0.03~eV~\AA{}$^{-1}$.

A relaxed configuration was considered valid if it met the force criterion and the adsorbate had neither dissociated nor desorbed. An adsorbate was classified as dissociated when any of its initial bonds (O--O or O--H) exceeded 1.5 times the sum of the covalent radii of the two atoms (Supplementary Fig.~5c), and as desorbed when no adsorbate--surface atom pair was within 1.5 times the sum of their covalent radii (Supplementary Fig.~5d). The lowest adsorption energy among valid configurations of each surface--adsorbate pair was taken as the estimate of its global-minimum adsorption energy (GMAE), $E_{\mathrm{ads}}^{\mathrm{GM}}$. Pairs without a valid configuration were left unlabeled, most often for OOH*, which tends to dissociate on surfaces that bind oxygen strongly\cite{kulkarni2018orr,siahrostami2013h2o2}.

\subsection{Energy calculations}

\subsubsection{Universal MLIP}
Energies and forces for both dataset construction and the evaluation of generated slab units were computed with SevenNet-Omni\cite{kim2026sevennetomni,park2024sevennet}, a universal machine-learning interatomic potential (MLIP) trained on multiple DFT databases. Slab, surface-energy and adsorption calculations used its oc20 channel, trained on RPBE\cite{hammer1999rpbe} data from OC20. Adsorption calculations included D3 dispersion with Becke--Johnson damping, D3(BJ)\cite{grimme2010d3,grimme2011bj}, using torch-dftd 0.5.3 with RPBE damping parameters. The mpa channel of SevenNet-Omni, trained on uncorrected PBE/PBE+U data of the Materials Project and Alexandria\cite{kim2026sevennetomni}, was used only for the bulk energies in bEAH, so that these energies lie on the same scale as the DFT convex hull.

\subsubsection{DFT calculations}
DFT calculations were used to validate the MLIP, and the settings of each calculation matched the training data of the SevenNet-Omni channel being validated. All calculations used VASP 6.5.1\cite{kresse1996vasp} with projector augmented-wave potentials\cite{blochl1994paw,kresse1999paw}. For the oc20 channel, slab calculations used RPBE\cite{hammer1999rpbe} with D3(BJ)\cite{grimme2010d3,grimme2011bj} and otherwise followed OC20 settings\cite{chanussot2021oc20}. For the mpa channel, bulk calculations followed the Materials Project protocol for the LeMat-Bulk hull, using spin-polarized PBE\cite{perdew1996pbe}, a 520~eV plane-wave cutoff and $\Gamma$-centered meshes of 64 k-points per \AA$^{-3}$ of reciprocal space. To account for differences in VASP and PAW-potential versions and input settings, bulk energies were aligned to the hull reference using per-element offsets derived by recalculating LeMat-Bulk structures with these settings.

\subsubsection{MLIP validation}
For the training set, 2,500 surfaces with valid GMAEs for all four adsorbates were selected at random, yielding 10,000 surface--adsorbate pairs. For each pair, the MLIP adsorption energy was compared with the DFT single-point value at the MLIP-relaxed geometry (Supplementary Fig.~6a). A separate comparison of total energies and force components used DFT single points on 10,000 configurations sampled at random from MLIP relaxation trajectories, 2,500 per adsorbate (Supplementary Fig.~6b,c).

For surfaces generated by stability-tuned SCALAR without conditioning, the analysis included 1,000 surface--adsorbate pairs, 250 each for H*, O*, OH* and OOH*. DFT single-point calculations were performed for the GMAE configurations and the corresponding clean slabs. MLIP and DFT adsorption energies, total energies and force components were compared for these pairs (Supplementary Fig.~17a,c,d).

Further DFT relaxation used a maximum force threshold of 0.03~eV~\AA{}$^{-1}$. A second sample comprised 1,000 configurations that converged and remained valid. For this sample, the MAE of MLIP adsorption energies relative to DFT was 0.056~eV before and 0.055~eV after DFT relaxation (Supplementary Fig.~17b). For bulk validation, 1,000 generated slab units were evaluated under periodic boundary conditions in all three directions. Predictions from the mpa channel were compared with offset-corrected DFT energies and DFT force components from single-point calculations (Supplementary Fig.~17e,f).

\subsection{Thermodynamic calculations}

\subsubsection{Surface energy}
The surface energy was calculated from the total energies of the slab and its parent bulk\cite{sun2013slabs},
\begin{equation}
\gamma=\frac{E_{\mathrm{slab}}-N\,e_{\mathrm{bulk}}}{2A},
\end{equation}
where $E_{\mathrm{slab}}$ is the energy of this slab with $N$ atoms, $e_{\mathrm{bulk}}$ is the energy per atom of the parent bulk, $A$ is the in-plane area and the factor 2 accounts for the two surfaces of the slab. Both energies were computed with the oc20 channel of SevenNet-Omni.

\subsubsection{Wulff construction}
The lowest surface energy among the terminations of an orientation, $\gamma_{\min}$, was taken as the surface energy of that orientation. The Wulff construction\cite{tran2016surface,ong2013pymatgen} included all enumerated orientations and their symmetry equivalents. To assess whether faceting could lower the energy of a surface with unit normal $\hat{\mathbf{n}}$, its orientation and all symmetry-equivalent orientations were excluded from the Wulff construction. The remaining orientations define the Wulff shape $W'$. The reference energy $\gamma_{\mathrm{ref}}$ is the support function of $W'$ along $\hat{\mathbf{n}}$,
\begin{equation}
\gamma_{\mathrm{ref}}(\hat{\mathbf{n}})=\max_{\mathbf{x}\in W'}\mathbf{x}\cdot\hat{\mathbf{n}}.
\end{equation}
Geometrically, $\gamma_{\mathrm{ref}}$ is the distance from the origin of the Wulff construction to the tangent plane of $W'$ normal to $\hat{\mathbf{n}}$, the closest such plane that leaves $W'$ entirely on the side of the origin. By Herring's faceting theorem\cite{herring1951surface}, $\gamma_{\mathrm{ref}}$ is the lowest energy per unit projected area attainable by combining the remaining facets at mean orientation $\hat{\mathbf{n}}$. An orientation appears on the Wulff shape if and only if $\gamma_{\min}<\gamma_{\mathrm{ref}}$.

\subsubsection{Adsorption free energies}
The adsorption energy of adsorbate X was calculated as
\begin{equation}
E_{\mathrm{ads},X}=E_{\mathrm{slab}+X}-E_{\mathrm{slab}}-\sum_{i}n_{X,i}E_{i},
\end{equation}
where $E_{\mathrm{slab}+X}$ and $E_{\mathrm{slab}}$ are the energies of the slab with and without the adsorbate, and $n_{X,i}$ and $E_{i}$ are the number of atoms and the reference energy of element $i$. The elemental reference energies were obtained from RPBE-D3(BJ) DFT calculations of H$_2$ and H$_2$O, with $E_{\mathrm{H}}=\tfrac{1}{2}E_{\mathrm{H_2}}$ and $E_{\mathrm{O}}=E_{\mathrm{H_2O}}-E_{\mathrm{H_2}}$\cite{norskov2004che,man2011oer}. GMAEs used as model conditions and labels are uncorrected adsorption energies. Adsorption free energies were obtained as $\Delta G_X=E_{\mathrm{ads},X}+c_X$, where the zero-point-energy and entropy corrections at 298 K, $c_X$, are 0.24, 0.07, 0.35 and 0.44~eV for H*, O*, OH* and OOH*, respectively. These values follow ref.~\cite{park2023ternary}, except that its constant solvation corrections for OH* and OOH* were not applied, because solvation energies vary among surfaces\cite{zhang2019solvation}. The same corrections were applied to the rewards, the reported overpotentials and the free-energy diagrams.

\subsubsection{Thermodynamic overpotentials}
Overpotentials were calculated with the computational hydrogen electrode\cite{norskov2004che}, which equates the free energy of a proton--electron pair with that of $\tfrac{1}{2}$H$_2$ at 0~V versus the reversible hydrogen electrode (RHE). The free energies $\Delta G_i$ of the $n$ proton--electron transfer steps in reaction order at this potential were
\begin{equation}
\begin{aligned}
\text{HER:}&\quad \Delta G_{\mathrm{H}},\ \ -\Delta G_{\mathrm{H}},\\
\text{2e-ORR:}&\quad \Delta G_{\mathrm{OOH}}-4.92\ \mathrm{eV},\ \ 3.52\ \mathrm{eV}-\Delta G_{\mathrm{OOH}},\\
\text{OER:}&\quad \Delta G_{\mathrm{OH}},\ \ \Delta G_{\mathrm{O}}-\Delta G_{\mathrm{OH}},\\
&\quad \Delta G_{\mathrm{OOH}}-\Delta G_{\mathrm{O}},\ \ 4.92\ \mathrm{eV}-\Delta G_{\mathrm{OOH}},\\
\text{4e-ORR:}&\quad \Delta G_{\mathrm{OOH}}-4.92\ \mathrm{eV},\ \ \Delta G_{\mathrm{O}}-\Delta G_{\mathrm{OOH}},\\
&\quad \Delta G_{\mathrm{OH}}-\Delta G_{\mathrm{O}},\ \ -\Delta G_{\mathrm{OH}},
\end{aligned}
\end{equation}
where 4.92 and 3.52~eV are the experimental free energies of 2H$_2$O $\rightarrow$ O$_2$ + 2H$_2$ and 2H$_2$O $\rightarrow$ H$_2$O$_2$ + H$_2$, respectively\cite{norskov2004che,man2011oer,siahrostami2013h2o2}. For $\Delta G_{\mathrm{rxn}}=\sum_i\Delta G_i$, the ideal free energy per step is $\Delta G_{\mathrm{rxn}}/n$. The largest excess over this value, divided by the elementary charge $e$, defines the overpotential\cite{man2011oer,viswanathan2012orr,kulkarni2018orr,siahrostami2013h2o2,norskov2005her},
\begin{equation}
\eta=\frac{1}{e}\max_i\left(\Delta G_i-\frac{\Delta G_{\mathrm{rxn}}}{n}\right).
\end{equation}
Supplementary Fig.~9b shows the distributions of $\eta$ calculated from the SCALAR GMAEs for each reaction.

\subsection{Stability evaluation}

\subsubsection{Bulk stability}
Generated slab units were evaluated as bulk crystals without relaxation. Bulk stability was measured by the bulk energy above hull, bEAH $=\max(0,E/N-E_{\mathrm{hull}})$, where $E/N$ is the mpa-channel energy per atom and $E_{\mathrm{hull}}$ is the hull energy per atom at the same composition. The compatible-PBE subset of LeMat-Bulk\cite{siron2025lemat} provided 5.16 million hull entries after excluding structures with large residual forces or known errors. Both energies were on the uncorrected PBE/PBE+U scale, without MP2020 compatibility corrections\cite{wang2021mp2020}. Training labels used DFT energies of the parent bulks relative to the LeMat-Bulk hull. Structures with bEAH below 0.1~eV~atom$^{-1}$ were considered stable.

\subsubsection{Surface stability}
Surface stability was measured in J m$^{-2}$ by the surface energy above hull,
\begin{equation}
\begin{aligned}
\mathrm{sEAH}&=\delta_{\mathrm{termination}}+\delta_{\mathrm{orientation}},\\
\delta_{\mathrm{termination}}&=\gamma-\gamma_{\min},\\
\delta_{\mathrm{orientation}}&=\max\left(0,\gamma_{\min}-\gamma_{\mathrm{ref}}\right),
\end{aligned}
\end{equation}
and surfaces with sEAH below 0.1~J~m$^{-2}$ were considered stable. The termination term $\delta_{\mathrm{termination}}$ is the excess surface energy relative to the lowest-energy termination of the same orientation. The orientation term $\delta_{\mathrm{orientation}}$ is the energy per unit projected area released when the lowest-energy termination facets into the remaining orientations, and it is zero for orientations on the Wulff shape (`Wulff construction'). Together, sEAH $=\gamma-\min(\gamma_{\min},\gamma_{\mathrm{ref}})$ is the excess of $\gamma$ over the lowest energy per unit projected area attainable at the same mean orientation. For training surfaces, both reference energies were calculated over all orientations and terminations enumerated for the parent bulk. A non-positive $\gamma_{\min}$ in any orientation made sEAH undefined for that bulk. OC20 surfaces were evaluated identically. Both stable fractions in Fig.~\ref{fig:dataset}c use only surfaces with defined sEAH.

The parent bulk was reconstructed from each generated slab unit by applying periodic boundary conditions in all three directions. The resulting crystal was converted to its conventional standard cell\cite{ong2013pymatgen}. Enumeration included orientations with $|h|,|k|,|l|\leq 2$ and the generated orientation. The generated termination was added to those of its orientation before calculating sEAH. If any step failed or a surface energy was non-positive, sEAH was left undefined and the slab unit was not counted as stable.

\subsection{Generative framework}
SCALAR combines a variational autoencoder (VAE) that encodes slab units into atom-wise latent representations, a conditional latent diffusion model that generates these representations, and reinforcement learning (RL) that refines the diffusion generator. This architecture adapts the VAE--diffusion--RL framework of Chemeleon2\cite{park2026chemeleon2}, which was developed for bulk crystals. The implementation retains the Transformer architectures and VAE loss weights\cite{park2026chemeleon2,joshi2025adit} and the denoising diffusion probabilistic model (DDPM) training formulation, with GRPO-based refinement\cite{park2026chemeleon2,shao2024grpo} using reward terms for creativity, bulk stability and diversity. For catalyst surfaces, SCALAR represents surface orientation and termination through slab units, with corresponding coordinate reconstruction loss and in-plane translation augmentation. The VAE and diffusion model were trained from scratch on the SCALAR dataset. For both models, slab units were split 90/5/5 into training, validation and test sets by hashing an identifier composed of the bulk, Miller index and termination, so different surfaces of the same bulk can belong to different sets. The models were trained and sampled on NVIDIA RTX 6000 Ada Generation GPUs.

\subsection{Variational autoencoder}
A variational autoencoder (VAE)\cite{kingma2014vae} was used to encode slab units $\mathcal{M}=(\mathbf{A},\mathbf{X},\mathbf{L})$ into continuous atom-wise latent representations and reconstruct their atomic structures. Both the encoder and decoder used eight-layer Transformers\cite{vaswani2017transformer,joshi2025adit} with a hidden dimension of 512, eight attention heads and a feed-forward dimension of 2,048. For each atom $i$, the encoder produced an eight-dimensional diagonal Gaussian posterior,
\begin{equation}
q_{\phi}(\mathbf{z}_i\mid\mathcal{M})=\mathcal{N}\!\left(\boldsymbol{\mu}_i,\operatorname{diag}(\boldsymbol{\sigma}_i^{2})\right).
\end{equation}
The decoder reconstructed atomic species and fractional coordinates for each atom, together with the three lattice lengths and three lattice angles of the slab unit.

The VAE was trained to minimize reconstruction errors while regularizing the latent distributions toward a standard normal prior. The loss terms and their weights followed Chemeleon2\cite{park2026chemeleon2}, except for the coordinate reconstruction loss, which was adapted to slab units as described below.

Fractional coordinates were treated as periodic only in the two in-plane directions. Along the surface normal, coordinate differences were left unwrapped because atomic heights determine the exposed termination. For atom $i$ of the $N$ atoms in a mini-batch and coordinate component $d$, the reconstruction error was
\begin{equation}
\begin{aligned}
\delta_{i,d}&=
\begin{cases}
(\hat{x}_{i,d}-x_{i,d})-\operatorname{round}(\hat{x}_{i,d}-x_{i,d}), & d=1,2,\\
\hat{x}_{i,3}-x_{i,3}, & d=3,
\end{cases}\\[6pt]
\mathcal{L}_{\mathrm{coord}}&=\frac{1}{3N}\sum_{i=1}^{N}\sum_{d=1}^{3}\delta_{i,d}^{2}.
\end{aligned}
\end{equation}
  To compensate for the lack of in-plane translational equivariance in the Transformer encoder and decoder, random in-plane translations were applied during training. At each training step, a common translation was applied to the inputs and reconstruction targets across the mini-batch. Surface-normal translations and rotations were excluded to preserve the canonical surface frame.

Training used the AdamW optimizer\cite{loshchilov2019adamw} with a learning rate of $10^{-4}$, $(\beta_1,\beta_2)=(0.9,0.95)$ and zero weight decay (Supplementary Table~2). The learning rate followed 2,000 warm-up steps and then cosine decay to zero. The model was trained for 1,000 epochs (576,000 optimization steps) with a global batch size of 4,096 and gradient clipping at 10. Reconstruction was evaluated by matching the decoded slab units to their inputs with StructureMatcher\cite{ong2013pymatgen} (Supplementary Fig.~18).

\subsection{Conditional latent diffusion}
A latent diffusion model was trained to generate atom-wise latent representations of slab units encoded by the VAE described above. The VAE encoder and decoder remained frozen throughout diffusion training. The denoising network was a 12-layer diffusion transformer (DiT)\cite{peebles2023dit} with a hidden dimension of 768, 12 attention heads and one token per atom\cite{park2026chemeleon2,peebles2023dit,joshi2025adit}.

Before encoding, the same random in-plane translation augmentation used in VAE training was applied to the slab units. Latent vectors were sampled from the VAE posteriors and divided by the training-set standard deviation to match the unit variance assumed by the diffusion noise schedule\cite{rombach2022ldm}. The resulting collection of scaled atomic latent vectors for a slab unit is denoted $\mathbf{Z}_0$. The diffusion model was trained using the denoising diffusion probabilistic model (DDPM) formulation\cite{ho2020ddpm}. The forward process was defined as
\begin{equation}
q(\mathbf{Z}_t\mid\mathbf{Z}_0)=\mathcal{N}\!\left(\sqrt{\bar{\alpha}_t}\,\mathbf{Z}_0,\,(1-\bar{\alpha}_t)\mathbf{I}\right),
\end{equation}
where $\bar{\alpha}_t=\prod_{s=1}^{t}(1-\beta_s)$. The variance schedule used 1,000 steps, with $\beta_t$ increasing linearly from $10^{-4}$ to $0.02$. The DiT predicted the Gaussian noise added to each atomic latent vector, conditioned on the diffusion step $t$ and condition vector $\mathbf{c}$. The noise-prediction objective was
\begin{equation}
\mathcal{L}_{\mathrm{diff}}=\mathbb{E}_{t,\mathbf{Z}_0,\mathbf{c},\boldsymbol{\epsilon}}\!\left[\frac{1}{N_{\mathcal{M}}d_z}\sum_{i=1}^{N_{\mathcal{M}}}\left\|\boldsymbol{\epsilon}_i-\boldsymbol{\epsilon}_{\theta,i}(\mathbf{Z}_t,t,\mathbf{c})\right\|_2^2\right],
\end{equation}
where $N_{\mathcal{M}}$ is the number of atoms in slab unit $\mathcal{M}$ and $d_z=8$ is the atomic latent dimension.

The model used five conditioning fields across eight channels: the element set, parent-bulk space group, parent-bulk bEAH, sEAH and one GMAE channel each for H*, O*, OH* and OOH*. The element set was encoded from a multi-hot vector using a multilayer perceptron (MLP), and the space group through a learned embedding. The six scalar channels were standardized using training-set statistics and mapped to Fourier features. Channel embeddings were then concatenated, projected to the DiT hidden dimension through an MLP and added to the diffusion-timestep embedding for adaptive layer normalization (adaLN-Zero)\cite{peebles2023dit}.

To allow generation with any specified subset of conditions, each channel was assigned a learned null embedding for unspecified values (Supplementary Fig.~2). The same embeddings represented missing labels during training, allowing slab units with incomplete labels to remain in the training set. During training, individual channels were independently replaced with null embeddings with probability 0.15, and all channels were replaced together with probability 0.10. The denoiser was thus trained to predict noise from partially specified and all-null inputs, with the all-null prediction serving as the unconditional term in classifier-free guidance (CFG)\cite{ho2022cfg}. Conditional and unconditional predictions were combined as
\begin{equation}
\hat{\boldsymbol{\epsilon}}_{\theta}=\boldsymbol{\epsilon}_{\theta}(\mathbf{Z}_t,t,\varnothing)+\omega\left[\boldsymbol{\epsilon}_{\theta}(\mathbf{Z}_t,t,\mathbf{c})-\boldsymbol{\epsilon}_{\theta}(\mathbf{Z}_t,t,\varnothing)\right],
\end{equation}
where $\omega$ is the guidance scale and $\varnothing$ denotes null embeddings in all eight channels.

The exponential moving average (EMA) checkpoint with the lowest validation loss was used for generation and is referred to as base SCALAR (Supplementary Table~2).

For generation, the number of atoms $N_{\mathcal{M}}$ was sampled from its empirical distribution in the training set. Sampling started from Gaussian noise and proceeded through 250 steps of the denoising diffusion implicit model (DDIM) sampler\cite{song2021ddim}, with the stochasticity parameter set to 1 (Supplementary Fig.~19). The guidance scale was set to $\omega=2.0$ for conditioned generation (Supplementary Fig.~7), whereas unconditional generation used no guidance. The sampled latents were multiplied by the training-set standard deviation and decoded into slab units using the frozen VAE decoder.

\subsection{Surrogate models}
To reduce the cost of calculating the Wulff reference energy $\gamma_{\mathrm{ref}}$ and GMAEs directly during RL, two surrogate models were trained: one to predict $\gamma_{\mathrm{ref}}$ and the other to predict the GMAEs of H*, O*, OH* and OOH*. Both models were trained on the SCALAR dataset, split into training, validation and test sets (90:5:5) by parent bulk and Miller index to keep terminations of the same orientation within one split. Missing labels were excluded from the corresponding loss terms.

Both surrogates used a frozen SevenNet-Omni backbone\cite{kim2026sevennetomni} with its oc20 channel to extract atomic features without the energy readout. The atomic graph was periodic in the two in-plane directions but nonperiodic along the surface normal to distinguish surface orientations and terminations. Atomic features were combined with fractional heights and processed by a two-layer Transformer with a hidden dimension of 128 and four attention heads. Learned queries for each output pooled the atomic features through attention, with the logarithm of the atom count included before the prediction layer. Each model contained approximately 0.5 million trainable parameters.

The $\gamma_{\mathrm{ref}}$ model used Huber loss on labeled samples. The adsorption-energy model combined Huber losses on the four GMAEs with an equally weighted overpotential term, since the reaction rewards depend on overpotentials calculated from these energies:
\begin{equation}
\begin{aligned}
\mathcal{L}_{\mathrm{ads}}={}&\frac{1}{|\mathcal{P}|}\sum_{(j,a)\in\mathcal{P}}\ell\!\left(\widehat{E}_{j,a}^{\mathrm{GM}}-E_{j,a}^{\mathrm{GM}}\right)\\
&+\frac{1}{|\mathcal{R}|}\sum_{r\in\mathcal{R}}\frac{1}{|\mathcal{S}_r|}\sum_{j\in\mathcal{S}_r}\\
&\quad\times\frac{\ell\!\left(\widehat{\eta}_{j,r}^{\mathrm{calc}}-\eta_{j,r}\right)+\ell\!\left(\widehat{\eta}_{j,r}^{\mathrm{direct}}-\eta_{j,r}\right)}{2}.
\end{aligned}
\end{equation}
Here, $\ell$ is the Huber loss with a threshold of 1, and $\widehat{E}_{j,a}^{\mathrm{GM}}$ and $E_{j,a}^{\mathrm{GM}}$ are the predicted and labeled GMAEs of adsorbate $a$ on slab unit $j$. $\mathcal{P}$ denotes slab unit--adsorbate pairs with adsorption-energy labels in a mini-batch, $\mathcal{R}$ comprises HER, 2e-ORR, OER and 4e-ORR, and $\mathcal{S}_r$ contains slab units with all adsorption-energy labels required for reaction $r$. The target overpotentials were calculated from labeled GMAEs as defined in `Thermodynamic overpotentials'. The two predicted overpotentials were obtained from the predicted GMAEs and an auxiliary direct-prediction head, respectively. Only the GMAE-derived predictions were used during RL.

Both surrogates used the AdamW settings and learning-rate schedule of the diffusion model, with a global batch size of 8,192, 1,000 epochs and gradient clipping at 1.0 (Supplementary Table~2). The checkpoint with the lowest validation loss was retained. Prediction accuracy was evaluated as the mean absolute error over available labels on the grouped test set of 131,005 slab units (Supplementary Fig.~3a). To examine which atoms each surrogate relies on, the gradients of its predictions with respect to the input features of each atom were aggregated by the depth of the atom below the exposed surface over the same test set (Supplementary Fig.~20).

\subsection{Reinforcement learning}
To optimize generation for stability, novelty and low overpotential, the diffusion denoiser was further trained with RL, while the VAE, condition encoder and surrogate models remained frozen. Since the rewards were calculated from decoded slab units and were not differentiable, the denoiser was trained with group relative policy optimization (GRPO)\cite{shao2024grpo}, a policy-gradient method that requires only reward values. The same optimization procedure was used for stability tuning and the RL stages of reaction-specific tuning, with stage-dependent rewards and initialization described below (Supplementary Fig.~4a).

\subsubsection{Group relative policy optimization}
Reverse diffusion was treated as a multistep decision process\cite{black2024ddpo}, in which each denoising step was a policy action and only the final decoded slab unit received a reward. RL rollouts used 50 stochastic DDIM steps\cite{song2021ddim} with the stochasticity parameter set to 1, compared with 250 steps for generation. All condition channels were set to null, and classifier-free guidance was not used. Each transition followed a Gaussian policy with a mean determined by the denoiser and a variance fixed by the DDIM schedule:
\begin{equation}
\pi_\theta(\mathbf{Z}_{t-1}\mid\mathbf{Z}_t)=\mathcal{N}\!\left(\boldsymbol{\mu}_\theta(\mathbf{Z}_t,t),\,\sigma_t^2\mathbf{I}\right).
\end{equation}
Transition log probabilities were averaged over atoms and latent dimensions because slab units differ in atom count. The final denoising step was deterministic and excluded from the objective.

Each RL loop generated groups of 64 samples, with the samples in a group sharing the atom count of a slab unit drawn from the training set. Rewards were standardized within each group to obtain advantages, and the clipped GRPO loss included a KL penalty against a fixed anchor policy:
\begin{equation}
\begin{aligned}
\mathcal{L}_{\mathrm{RL}}={}&\frac{1}{|\mathcal{B}|}\sum_{i\in\mathcal{B}}\frac{1}{T}\sum_{t}\Big[-\min\big(\rho_{i,t}A_i,\\
&\quad\operatorname{clip}(\rho_{i,t},1-\kappa,1+\kappa)A_i\big)+\lambda D_{i,t}\Big],\\[6pt]
A_i={}&\frac{R_i-\operatorname{mean}_{\mathcal{G}}(R)}{\operatorname{std}_{\mathcal{G}}(R)+10^{-4}},\\[6pt]
\rho_{i,t}={}&\frac{\pi_\theta(\mathbf{Z}_{t-1}^{(i)}\mid\mathbf{Z}_t^{(i)})}{\pi_{\theta_{\mathrm{old}}}(\mathbf{Z}_{t-1}^{(i)}\mid\mathbf{Z}_t^{(i)})}.
\end{aligned}
\end{equation}
Here, $\mathcal{B}$ is the update batch, $T=50$, and the inner sum covers the 49 stochastic transitions. The reward $R_i$ is defined in `Rewards', and $\pi_{\theta_{\mathrm{old}}}$ denotes the policy that generated the current loop's samples. The anchor policy was a frozen copy of the denoiser at the start of each RL run. With equal transition variances, the KL term $D_{i,t}$ was calculated from the squared difference between policy and anchor means divided by $2\sigma_t^2$, averaged over atoms and latent dimensions.

The clipping range $\kappa$ was $10^{-3}$ and the KL coefficient $\lambda$ was 0.04. The other settings are listed in Supplementary Table~2.

\subsubsection{Rewards}
The reward of sample $i$ was a weighted sum of reward terms, with the terms and their weights $w_k$ set for each training stage (Supplementary Fig.~4b):
\begin{equation}
R_i=\sum_k w_k\,\tilde{r}_{i,k}.
\end{equation}
The terms were min--max normalized to $[0,1]$ over the samples of an RL loop to give $\tilde{r}_{i,k}$. Terms that could not be calculated were given their worst value, and samples that failed structural checks received the lowest total reward in the loop. This aggregation and the creativity, diversity and bulk-stability terms followed Chemeleon2\cite{park2026chemeleon2}.

Creativity favored slab units that were unique within the loop and whose recovered parent bulk was novel relative to the parent bulks of the SCALAR dataset, both judged with StructureMatcher\cite{ong2013pymatgen}.

Diversity rewarded each sample by how much it lowered the squared maximum mean discrepancy (MMD$^2$)\cite{park2026chemeleon2,gretton2012mmd} between embeddings of the samples in the loop and of a reference set of slab units. Composition and structure were scored separately, using atom-averaged atom-type embeddings and atom-averaged latent vectors of the frozen VAE encoder, respectively.

Bulk stability penalized the bEAH of each generated structure, calculated from SevenNet-Omni single-point energies with a convex hull of Materials Project\cite{jain2013mp} and Alexandria\cite{schmidt2023alexandria} phases:
\begin{equation}
r_{\mathrm{bulk}}=-\frac{\min\!\left(\mathrm{bEAH},\,1~\mathrm{eV~atom^{-1}}\right)}{1~\mathrm{eV~atom^{-1}}}.
\end{equation}

The surface-stability term penalized the sEAH of each generated slab unit, defined in `Surface stability' as the sum of two terms. The termination term $\delta_{\mathrm{termination}}$, the excess surface energy of the generated termination over the most stable termination of the same orientation, was calculated directly from SevenNet-Omni single-point energies of these terminations. The orientation term, the excess of their lowest surface energy $\gamma_{\min}$ over the Wulff reference energy $\gamma_{\mathrm{ref}}$ of the parent bulk, used $\gamma_{\min}$ from the same calculations and the surrogate prediction $\hat{\gamma}_{\mathrm{ref}}$. The term was
\begin{equation}
\begin{aligned}
r_{\mathrm{surf}}={}&-\frac{1}{1~\mathrm{J~m^{-2}}}\min\!\Big(\delta_{\mathrm{termination}}\\
&+\max\!\left(0,\gamma_{\min}-\hat{\gamma}_{\mathrm{ref}}\right),\,1~\mathrm{J~m^{-2}}\Big).
\end{aligned}
\end{equation}

The overpotential term, used in reaction-specific tuning, depended only on $\eta$ and allowed the model to find the combination of adsorption energies that lowered it. For each generated slab unit, $\eta$ was calculated from the surrogate-predicted GMAEs of all intermediates of the reaction. For HER, OER and 4e-ORR, the term was
\begin{equation}
r_{\eta}=-\frac{\min(\eta,\,3~\mathrm{V})}{3~\mathrm{V}}.
\end{equation}
For 2e-ORR, $\eta$ reflects the activity for H$_2$O$_2$ production but not the selectivity against water formation. Surfaces that bind O* strongly can break the O--O bond of OOH* and reduce O$_2$ to water\cite{siahrostami2013h2o2}, so the $\eta$-based score of the 2e-ORR term was multiplied by a factor that penalized strong O* binding:
\begin{equation}
\begin{aligned}
r_{\eta}={}&\left(1-\frac{\min(\eta,\,3~\mathrm{V})}{3~\mathrm{V}}\right)\\
&\times\min\!\left(\max\!\left(\frac{\Delta G_{\mathrm{O}}}{1.82~\mathrm{eV}},0\right),1\right)-1.
\end{aligned}
\end{equation}
Here, the factor is one for $\Delta G_{\mathrm{O}}$ of at least 1.82~eV, the value of Ag(111) in the SCALAR dataset, and falls linearly to zero at $\Delta G_{\mathrm{O}}=0$. Ag(111) served as the reference because it lies near the boundary between H$_2$O$_2$ and water production, giving either product depending on the potential and pH\cite{blizanac2007ag}.

\subsubsection{Stability tuning}
Stability tuning trained base SCALAR with RL using five reward terms: creativity, bulk stability, surface stability, composition diversity and structure diversity (Supplementary Fig.~4b). The diversity reference set was sampled from the training set. The resulting model is referred to as stability-tuned SCALAR.

\subsubsection{Reaction-specific tuning}
A separate model was trained for each of HER, 2e-ORR, OER and 4e-ORR, with the same stages and reward weights for all four reactions. Each model was obtained from base SCALAR by fine-tuning and two subsequent RL stages for stability and for overpotential, referred to as the stability stage and the overpotential stage (Supplementary Fig.~12). The fine-tuning set of each reaction consisted of slab units from all splits of the SCALAR dataset whose $\eta$, calculated from labeled GMAEs, was in the lowest 5\% of slab units labeled for that reaction and which met the bulk and surface stability criteria. To limit forgetting of the training distribution, each epoch combined the fine-tuning set and an equal number of slab units newly drawn at random from the entire training set. Fine-tuning started from base SCALAR and used its training objective for 400 epochs, with a learning rate of $10^{-5}$, an effective batch size of 4,096 and an EMA decay of 0.999 (Supplementary Table~2).

The stability stage started from the final EMA weights of the fine-tuned model and used the reward terms and weights of stability tuning, except that the diversity reference set was sampled from the fine-tuning set of the reaction. The overpotential stage started from the final weights of the stability stage and added the overpotential term of the reaction (Supplementary Fig.~4b). In this stage, composition diversity counted only the redundancy among the samples of the loop, not their resemblance to the reference set, and structure diversity was not used. In the last loops of this stage for OER and 4e-ORR, $\eta$ was calculated from MLIP-relaxed adsorption configurations instead of the surrogate-predicted GMAEs (Supplementary Table~2). To test the contribution of each part, the procedure was compared for OER with four variants, each omitting or modifying one part (Supplementary Fig.~4c,d). The final weights of the overpotential stage formed reaction-tuned SCALAR for that reaction.

\subsection{Generation and evaluation of surfaces}
For each model and condition, 1,000 slab units were generated with a fixed random seed. The ideal target for OER and 4e-ORR consisted of the GMAEs at which every electrochemical step is thermoneutral at the equilibrium potential: 0.88, 2.39 and 3.25~eV for OH*, O* and OOH*, respectively.

The bEAH, sEAH, GMAEs and $\eta$ of the generated slab units were calculated as described above, and the surrogate models were used only for the RL rewards. The two stability criteria were combined into the slab stability index
\begin{equation}
S=\max\left(\frac{\mathrm{bEAH}}{0.1~\mathrm{eV~atom^{-1}}},\ \frac{\mathrm{sEAH}}{0.1~\mathrm{J~m^{-2}}}\right),
\end{equation}
and surfaces with $S<1$ were counted as stable slabs. A target was counted as met when the GMAE lay within $\pm$0.2 or $\pm$0.5~eV of the target value, and joint targets required this for every conditioned adsorbate.

Structural identity was determined with the StructureMatcher of pymatgen\cite{ong2013pymatgen}. Uniqueness was assessed by comparing the slab units within each set, read as three-dimensional periodic crystals, and novelty by comparing the recovered parent bulk with the parent bulks of the SCALAR dataset that share its reduced composition. A surface whose reduced composition does not appear in the SCALAR dataset was counted as having a novel composition. A chemical system was defined as the set of elements irrespective of stoichiometry, and the element frequency as the fraction of surfaces containing a given element. The other generators were evaluated in the same way on 1,000 samples each, and the novelty of each was assessed against all public splits of its own training dataset (Supplementary Table~1). The parent bulks of the catalyst-surface generators were recovered from their generated slabs in the same way.

\section{Data availability}
The bulk structures used to construct the SCALAR dataset are publicly available from LeMat-Bulk (\url{https://huggingface.co/datasets/LeMaterial/LeMat-Bulk}). The SCALAR dataset and the generated surfaces analyzed in this study are available from the corresponding authors upon reasonable request.

\section{Code availability}
The source code for SCALAR is available on GitHub (\url{https://github.com/yjunho/SCALAR}), and the trained model checkpoints are available on Hugging Face (\url{https://huggingface.co/yjunho/SCALAR}). The surface construction, stability and adsorption energy calculations for the SCALAR dataset were performed with ARCAS, which is also available on GitHub (\url{https://github.com/Sihyun-Joo/arcas}).

\section{Use of AI tools}
Claude Opus 5.6 and Codex with GPT-6.3 Astra were used to assist with writing and code development. All AI-assisted text and code were reviewed by the authors.

\section{Acknowledgments}
This work was supported by the National Research Foundation of Korea (NRF) grants funded by the Korea government (MSIT) (RS-2026-25607361, RS-2023-00247245 and RS-2025-00555813). This work was also supported by the InnoCORE program of the Ministry of Science and ICT (1.260005.01). The computational work was supported by the National Supercomputing Center with supercomputing resources including technical support (KSC-06-2026-CRE-10184).

\section{Author contributions}
J.Y. developed the generative framework, trained the models, and evaluated the generated catalyst surfaces. S.J. developed the atomistic simulation workflow, constructed the catalyst surface dataset, and performed the DFT calculations. J.Y. and S.J. analyzed the results and wrote the manuscript. J.P., B.P. and S.L. contributed to project discussions. Y.S.J., O.K., D.K. and S.H. conceived the study, supervised the project, and revised the manuscript. All authors reviewed and approved the final manuscript.

\section{Competing interests}
The authors declare no competing interests.

\bibliography{references}

\end{document}

\begin{center}
{\Large\bfseries Supplementary Information}\\[4pt]
Direct generation of stable catalyst surfaces from target reaction energetics
\end{center}

\section*{Supplementary Figures}

\begin{center}
\includegraphics[width=180mm]{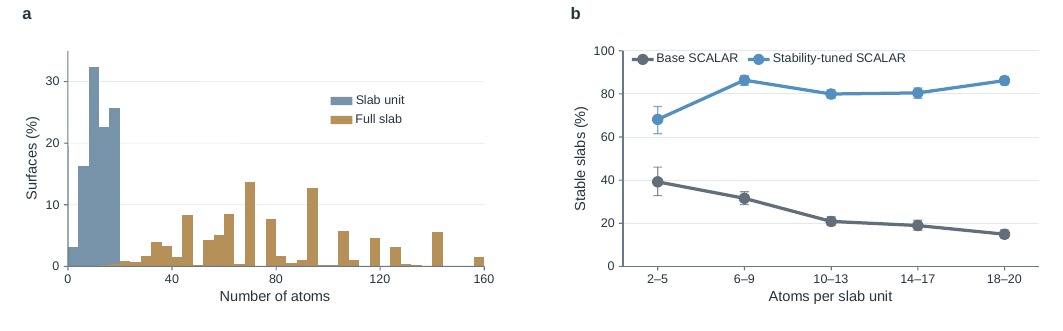}
\captionof{figure}{\textbf{Stability by atom count.} \textbf{a,} Distributions of the number of atoms in slab units and in the corresponding full slabs of the SCALAR dataset. \textbf{b,} Percentage of stable slabs by the number of atoms in the slab unit, for 5,000 surfaces each from unconditional generation with base SCALAR and stability-tuned SCALAR. Error bars show 95\% Wilson intervals.}
\end{center}\clearpage
\begin{center}
\includegraphics[width=180mm]{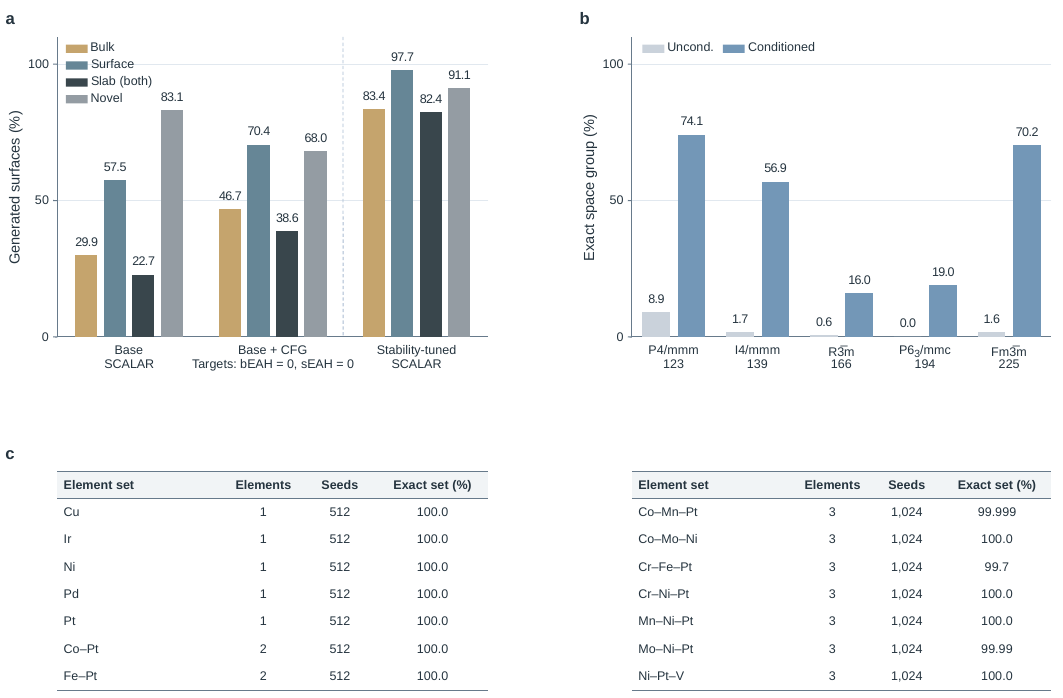}
\captionof{figure}{\textbf{Per-field conditional generation.} \textbf{a,} Bulk, surface and slab stability pass rates and novelty of the parent bulk for 1,000 surfaces each from base SCALAR, base SCALAR with CFG toward stability and stability-tuned SCALAR. \textbf{b,} Percentage of surfaces with the requested parent-bulk space group, for 1,000 surfaces from unconditional generation and 1,000 per target from conditioned generation with base SCALAR. Space groups were determined with symmetry tolerances of 0.1~\AA{} and 5$^{\circ}$. \textbf{c,} Percentage of surfaces with exactly the requested element set, over all seeds and OH* GMAE targets.}
\end{center}\clearpage
\begin{center}
\includegraphics[width=180mm]{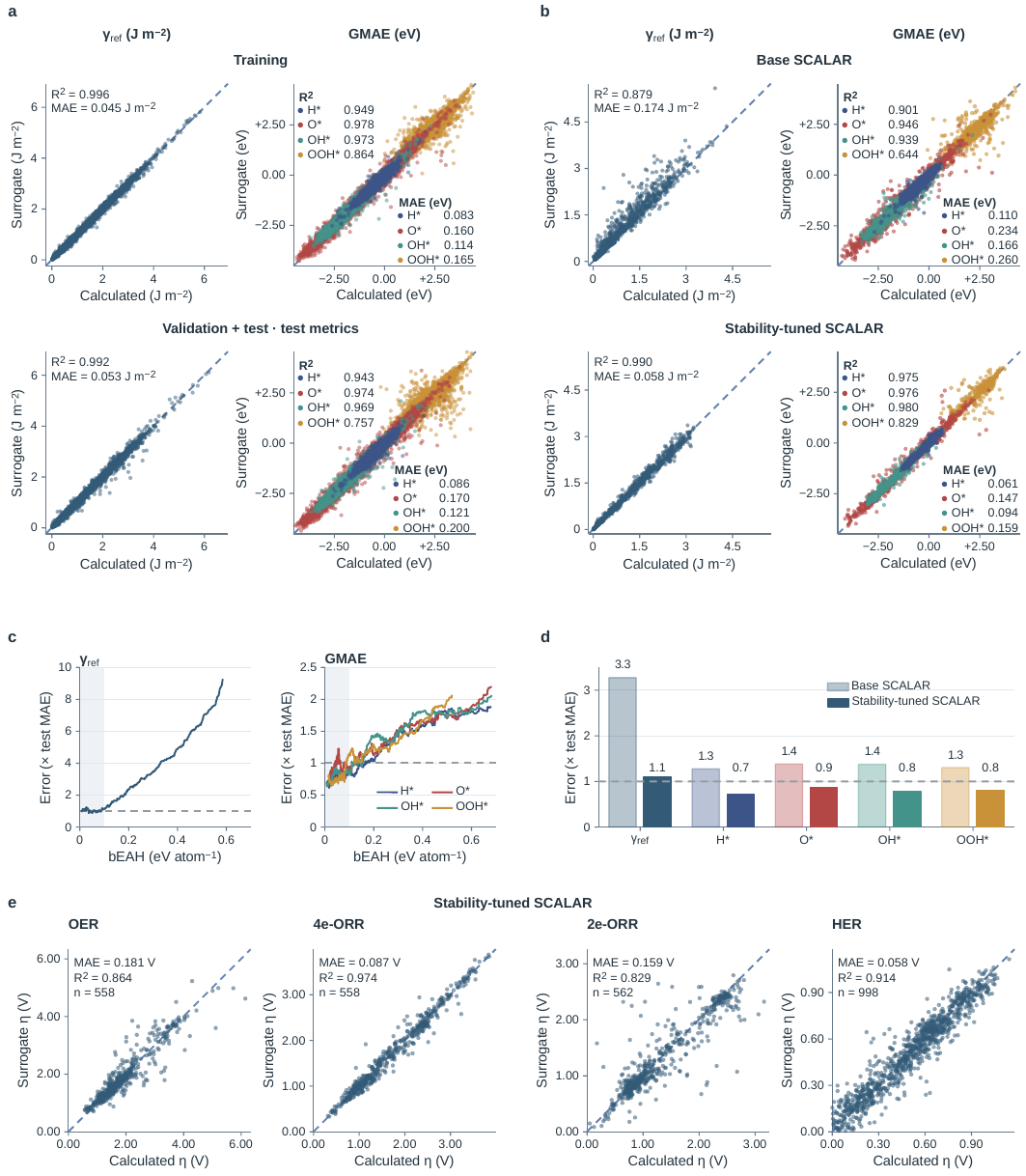}
\captionof{figure}{\textbf{Surrogate accuracy.} Surrogate predictions of $\gamma_{\mathrm{ref}}$ and GMAEs against values calculated with the MLIP. \textbf{a,} 4,000 randomly selected surfaces per quantity from the training split (top) and from the validation and test splits (bottom) of the SCALAR dataset, with $R^2$ and MAE over the full training split (top) and test split (bottom). \textbf{b,} 1,000 surfaces each from base SCALAR and stability-tuned SCALAR. \textbf{c,} Absolute error on the generated surfaces relative to the test MAE (dashed lines), against the bEAH of the parent bulk. Lines show running means, and shading marks bEAH $<$ 0.1~eV~atom$^{-1}$. \textbf{d,} MAE on the generated surfaces relative to the test MAE (dashed line). \textbf{e,} $\eta$ from surrogate GMAEs against $\eta$ from MLIP GMAEs for surfaces generated by stability-tuned SCALAR.}
\end{center}\clearpage
\begin{center}
\includegraphics[width=180mm]{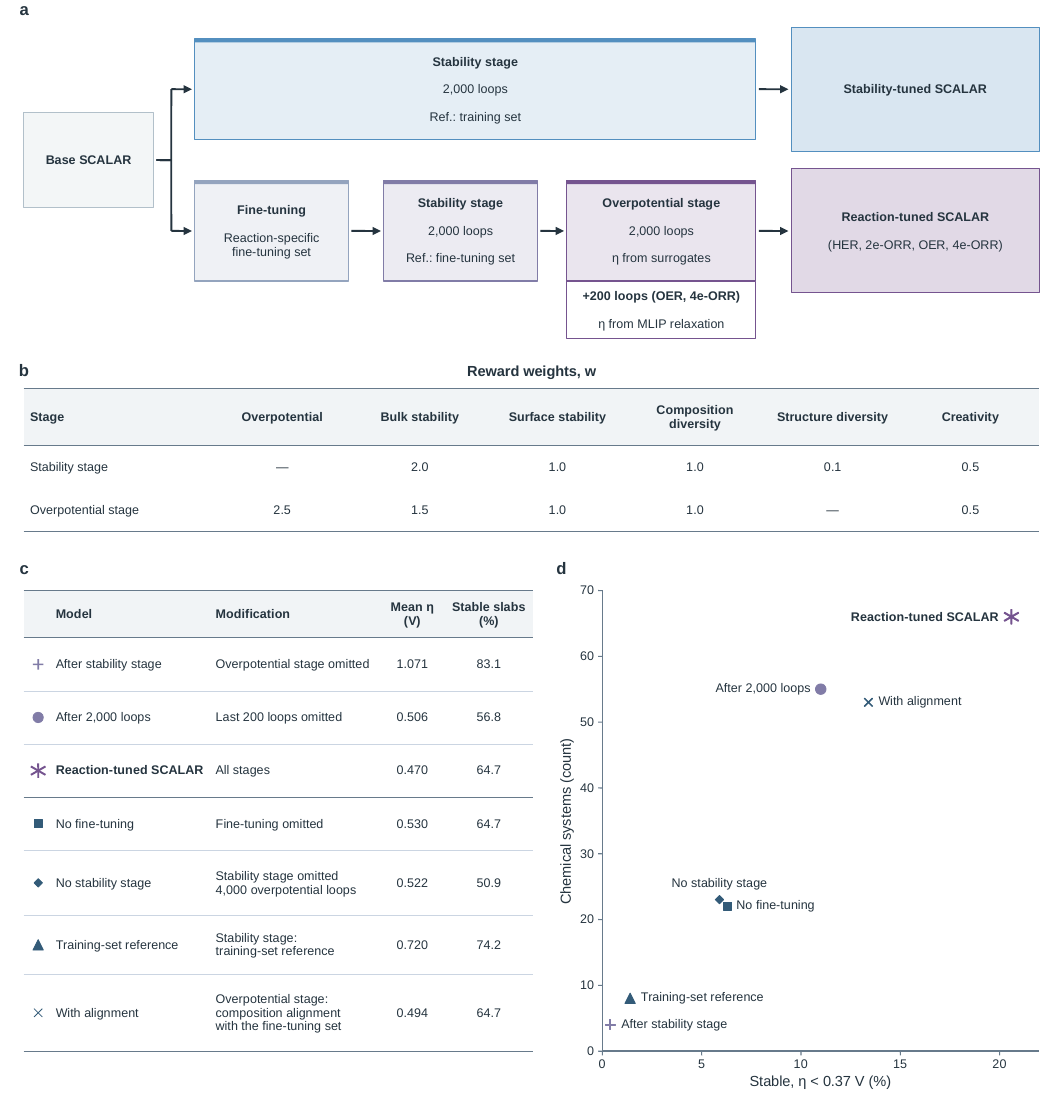}
\captionof{figure}{\textbf{RL training scheme.} \textbf{a,} Schematic of stability tuning (top) and reaction-specific tuning (bottom), with the reference sets (Ref.) of the diversity rewards. \textbf{b,} Reward weights of the stability and overpotential stages. \textbf{c,} Mean $\eta$ and percentages of stable slabs for OER from reaction-tuned SCALAR and from models that omit or change part of reaction-specific tuning. Only reaction-tuned SCALAR includes the last 200 loops of the overpotential stage. \textbf{d,} Number of chemical systems among stable slabs with $\eta$ below 0.37~V against the percentage of such slabs, for 1,000 surfaces from each model in \textbf{c}.}
\end{center}\clearpage
\begin{center}
\includegraphics[width=180mm]{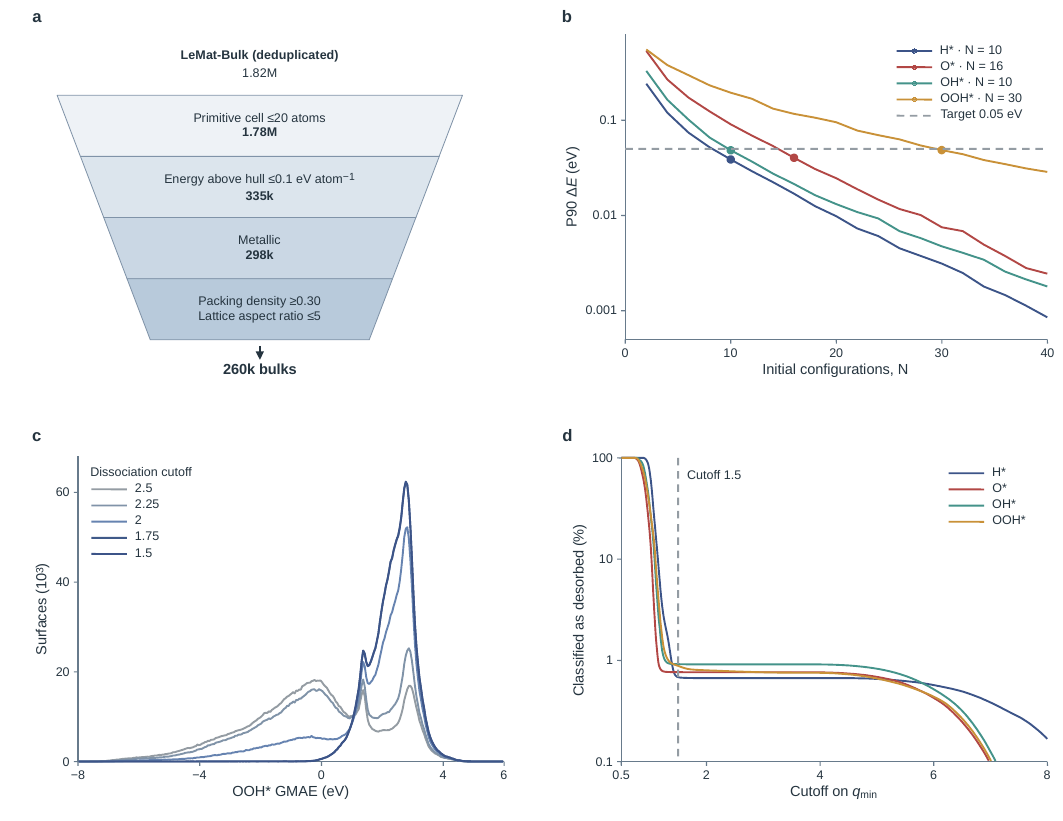}
\captionof{figure}{\textbf{Details of dataset construction process.} \textbf{a,} Number of bulk structures remaining after each filter. \textbf{b,} Convergence test for the number of initial configurations $N$. For each of 1,000 pilot surfaces, $\Delta E$ is the lowest adsorption energy among $N$ randomly drawn valid configurations minus the extended-search minimum over up to 100 configurations, averaged over draws. P90 denotes the 90th percentile of $\Delta E$ across surfaces. Filled circles mark the selected $N$. \textbf{c,} Distributions of OOH* GMAEs at different dissociation cutoffs. The cutoff is the largest allowed ratio of any bond length in the adsorbate to the sum of the covalent radii of the two bonded atoms. GMAEs were redetermined at each cutoff for surfaces with a valid OOH* configuration at every cutoff. A cutoff of 1.5 was selected for the dataset. \textbf{d,} Percentages of adsorption trials classified as desorbed at different cutoffs. A configuration is classified as desorbed when its contact ratio $q_{\min}$, the smallest ratio of an adsorbate--surface atom distance to the sum of the covalent radii of the two atoms, exceeds the cutoff. A cutoff of 1.5 was selected for the dataset.}
\end{center}\clearpage
\begin{center}
\includegraphics[width=180mm]{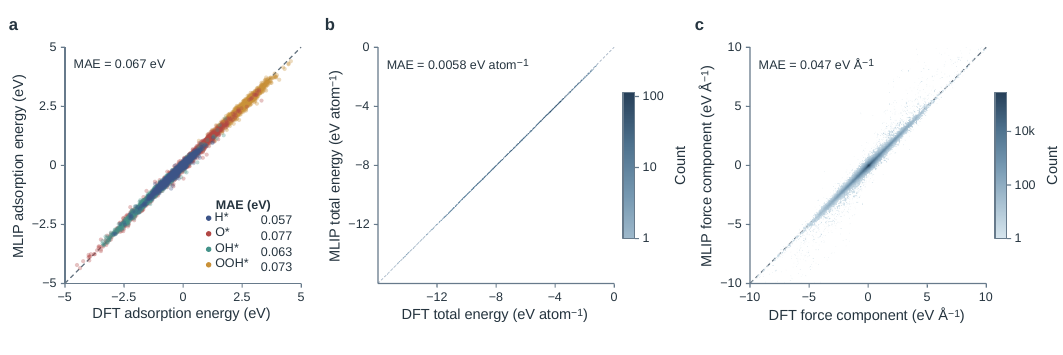}
\captionof{figure}{\textbf{MLIP validation for the SCALAR dataset.} Comparison of SevenNet-Omni and DFT on the SCALAR dataset. \textbf{a,} Adsorption energies of 10,000 surface--adsorbate pairs in their GMAE configurations (2,500 per adsorbate). \textbf{b,c,} Total energies per atom (\textbf{b}) and atomic force components (\textbf{c}) of 10,000 adsorbed slabs randomly sampled from the MLIP relaxation trajectories (2,500 per adsorbate).}
\end{center}\clearpage
\begin{center}
\includegraphics[width=180mm]{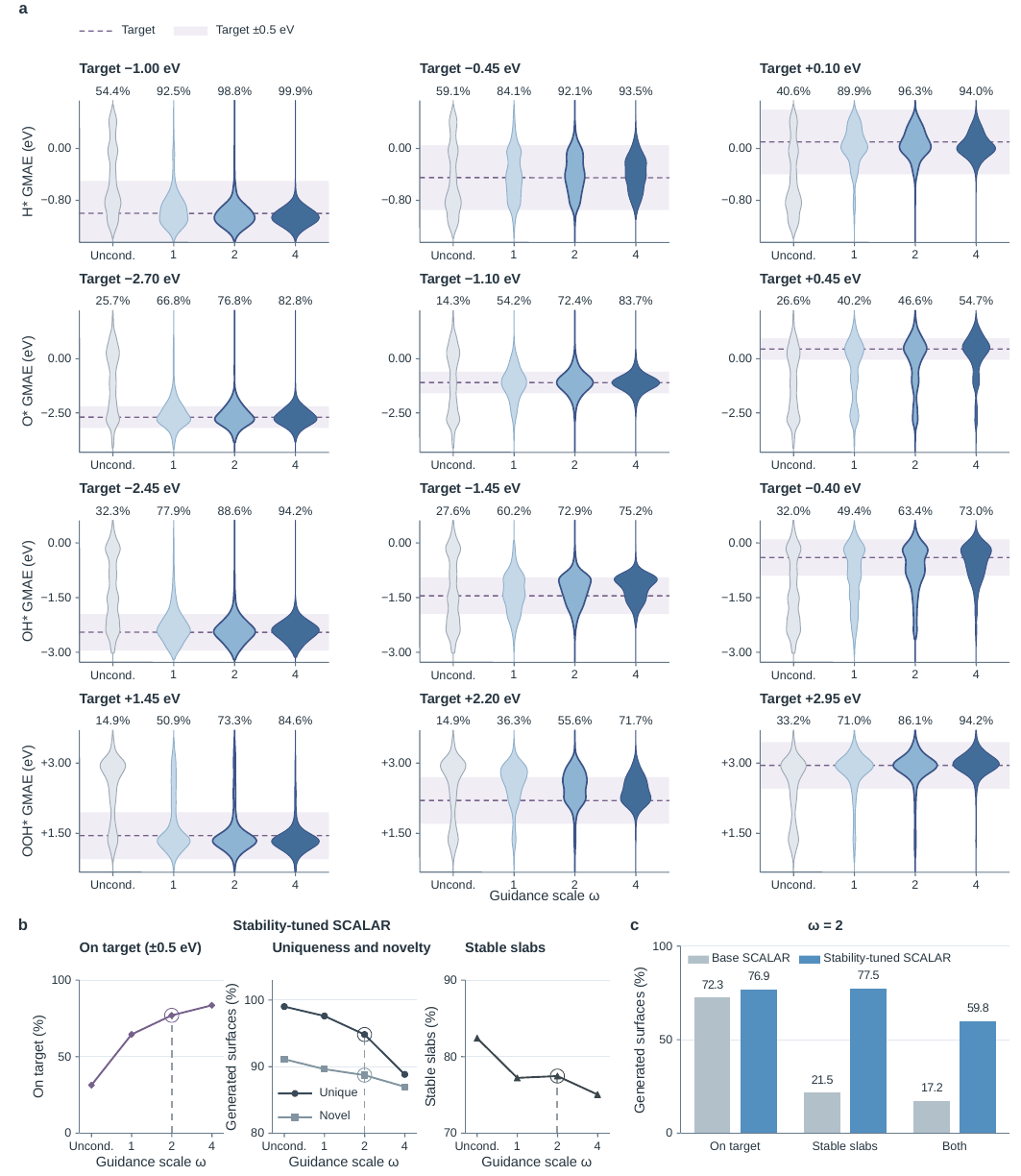}
\captionof{figure}{\textbf{Guidance scale.} Surfaces generated by stability-tuned SCALAR conditioned on one GMAE target at a time, with 1,000 surfaces per target and guidance scale $\omega$. \textbf{a,} GMAE distributions for unconditional and conditioned generation at three targets per adsorbate, with hit rates within $\pm$0.5~eV of each target. \textbf{b,} Hit rates within $\pm$0.5~eV, uniqueness, novelty and percentages of stable slabs against $\omega$, averaged over the twelve targets. Open circles mark the $\omega$ used in this work. \textbf{c,} Hit rates within $\pm$0.5~eV, percentages of stable slabs and percentages meeting both for base SCALAR and stability-tuned SCALAR, averaged over the twelve targets.}
\end{center}\clearpage
\begin{center}
\includegraphics[width=180mm]{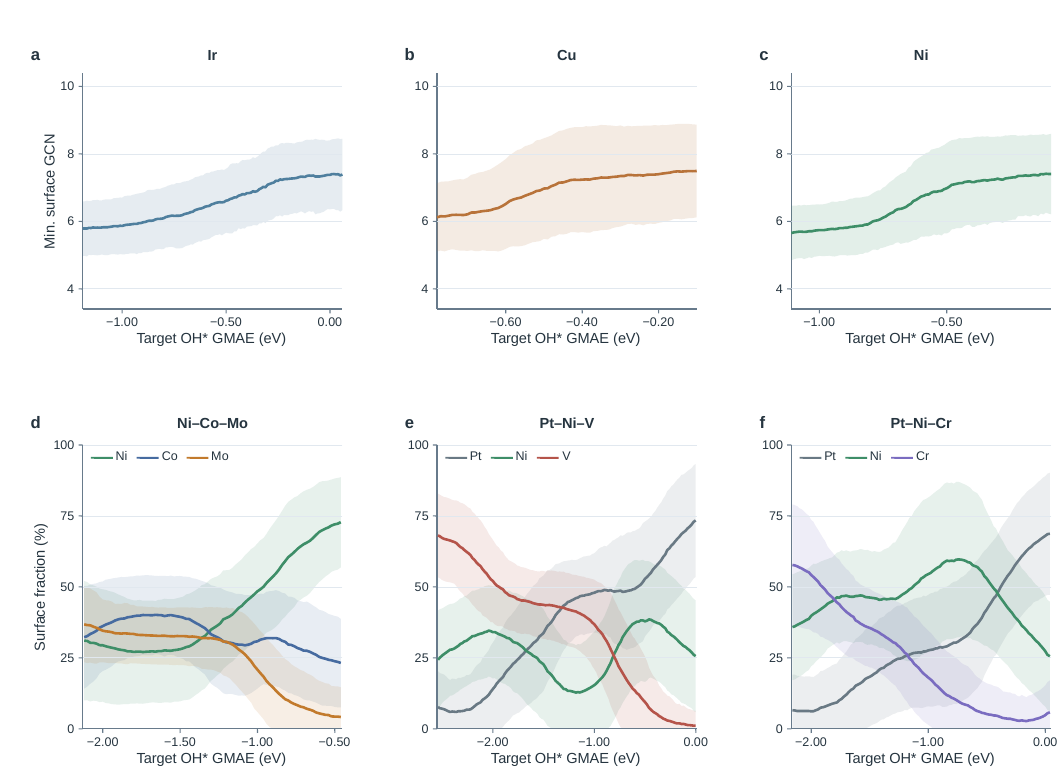}
\captionof{figure}{\textbf{Surface responses in other systems.} Surfaces generated with stability-tuned SCALAR for fixed element sets while varying only the requested OH* GMAE target. \textbf{a--c,} Minimum GCN among surface atoms for Ir (\textbf{a}), Cu (\textbf{b}) and Ni (\textbf{c}). \textbf{d--f,} Fraction of surface atoms of each element for Ni--Co--Mo (\textbf{d}), Pt--Ni--V (\textbf{e}) and Pt--Ni--Cr (\textbf{f}). Lines show means and shading $\pm$1 standard deviation across 512 (\textbf{a--c}) and 1,024 (\textbf{d--f}) seeds.}
\end{center}\clearpage
\begin{center}
\includegraphics[width=180mm]{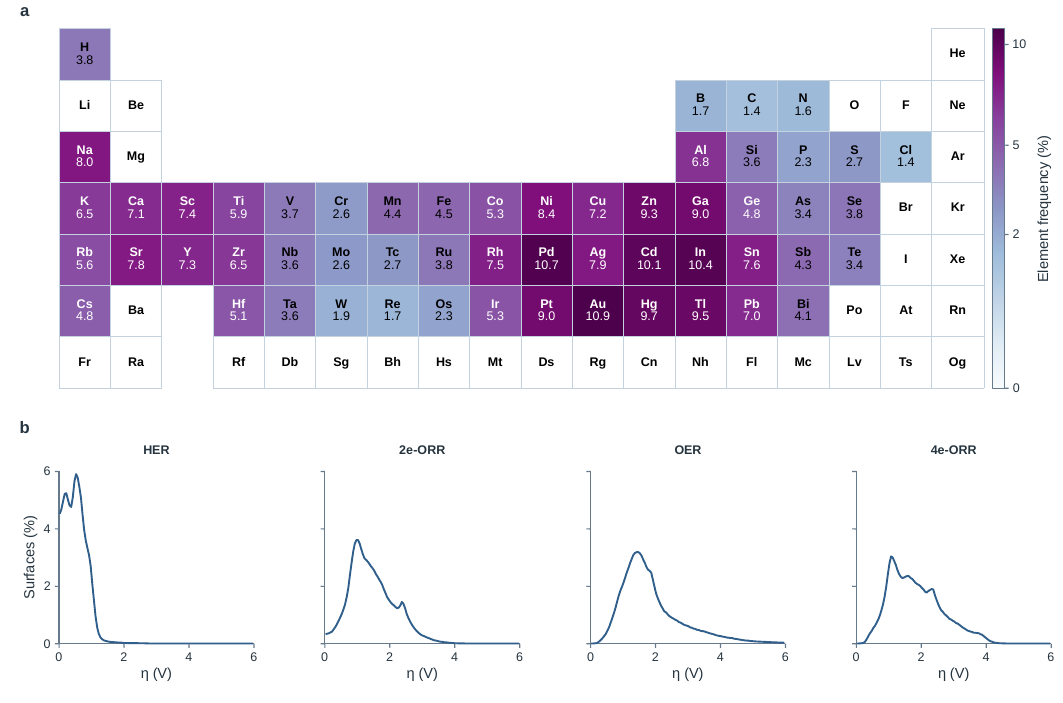}
\captionof{figure}{\textbf{SCALAR dataset distributions.} \textbf{a,} Percentage of the 2.63 million surfaces that contain each element. \textbf{b,} Distributions of the thermodynamic overpotential $\eta$ for HER, 2e-ORR, OER and 4e-ORR, calculated from the GMAEs of each surface, in 0.05~V bins.}
\end{center}\clearpage
\begin{center}
\includegraphics[width=180mm]{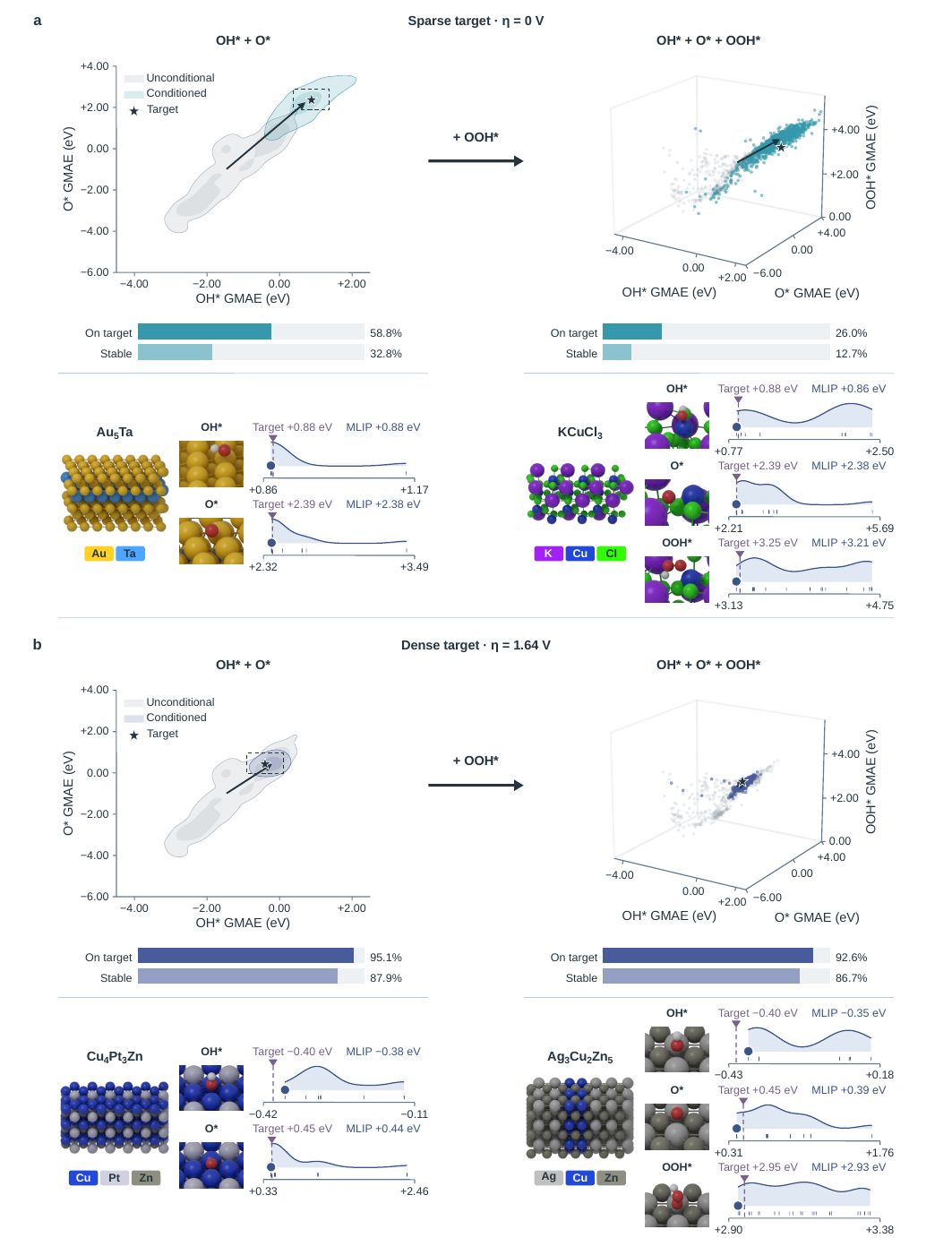}
\captionof{figure}{\textbf{Joint adsorption-energy targets.} \textbf{a,b,} GMAEs of 1,000 surfaces each from stability-tuned SCALAR without conditions and with CFG toward the sparse (\textbf{a}) and dense (\textbf{b}) OER targets. Left, conditioning on OH* and O*, with the box marking $\pm$0.5~eV around the target. Right, conditioning on OH*, O* and OOH*. Arrows show the shift of the median. Below, percentages of surfaces within $\pm$0.5~eV of all conditioned targets and of stable slabs. Bottom, examples of generated surfaces and enlarged views of their global-minimum configurations. Beside each example, MLIP adsorption energies of the valid configurations, with ticks marking individual configurations.}
\end{center}\clearpage
\begin{center}
\includegraphics[width=180mm]{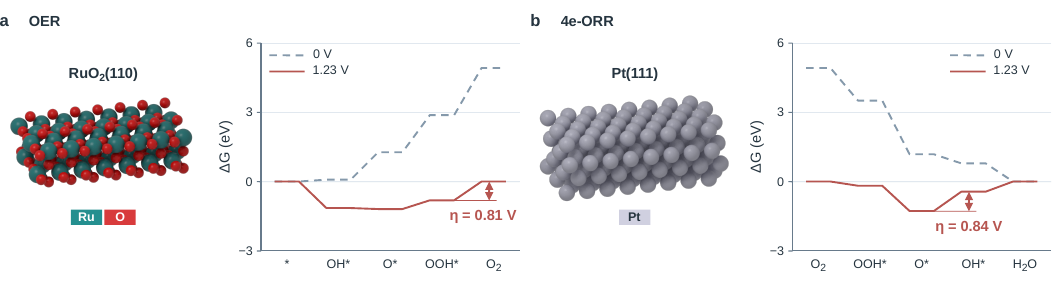}
\captionof{figure}{\textbf{Overpotentials of RuO$_2$(110) and Pt(111).} \textbf{a,b,} Surface structures of RuO$_2$(110) for OER (\textbf{a}) and Pt(111) for 4e-ORR (\textbf{b}), with their free-energy diagrams at 0~V and 1.23~V from MLIP GMAEs. Arrows mark the thermodynamic overpotential $\eta$.}
\end{center}\clearpage
\begin{center}
\includegraphics[width=180mm]{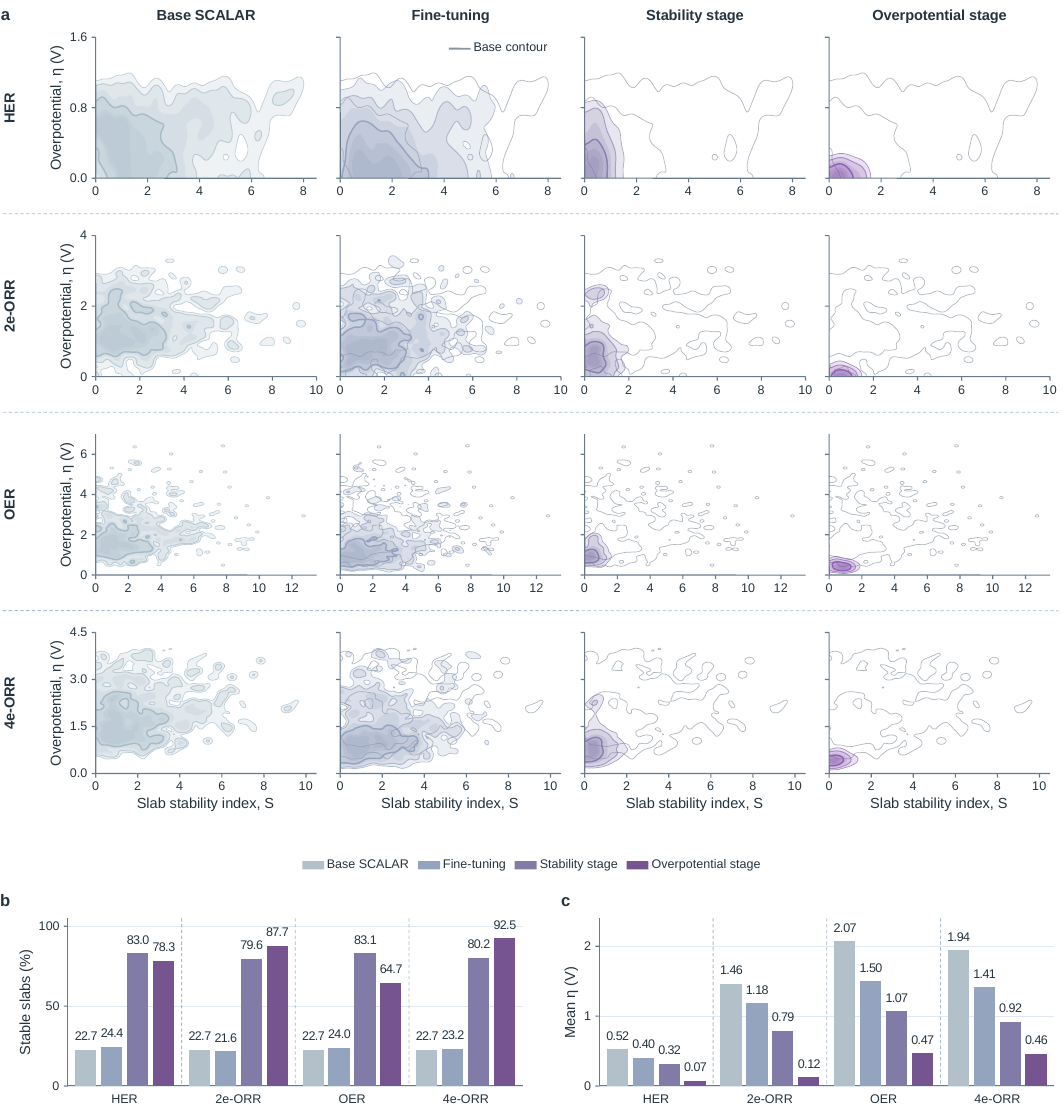}
\captionof{figure}{\textbf{Reaction-specific tuning stages.} Unconditional generation with base SCALAR and after each stage of reaction-specific tuning for HER, 2e-ORR, OER and 4e-ORR, with 1,000 surfaces per stage. The overpotential stage gives reaction-tuned SCALAR. \textbf{a,} Joint distributions of the slab stability index $S$ and thermodynamic overpotential $\eta$. \textbf{b,} Percentages of stable slabs. \textbf{c,} Mean $\eta$ of the surfaces in \textbf{a}.}
\end{center}\clearpage
\begin{center}
\includegraphics[width=180mm]{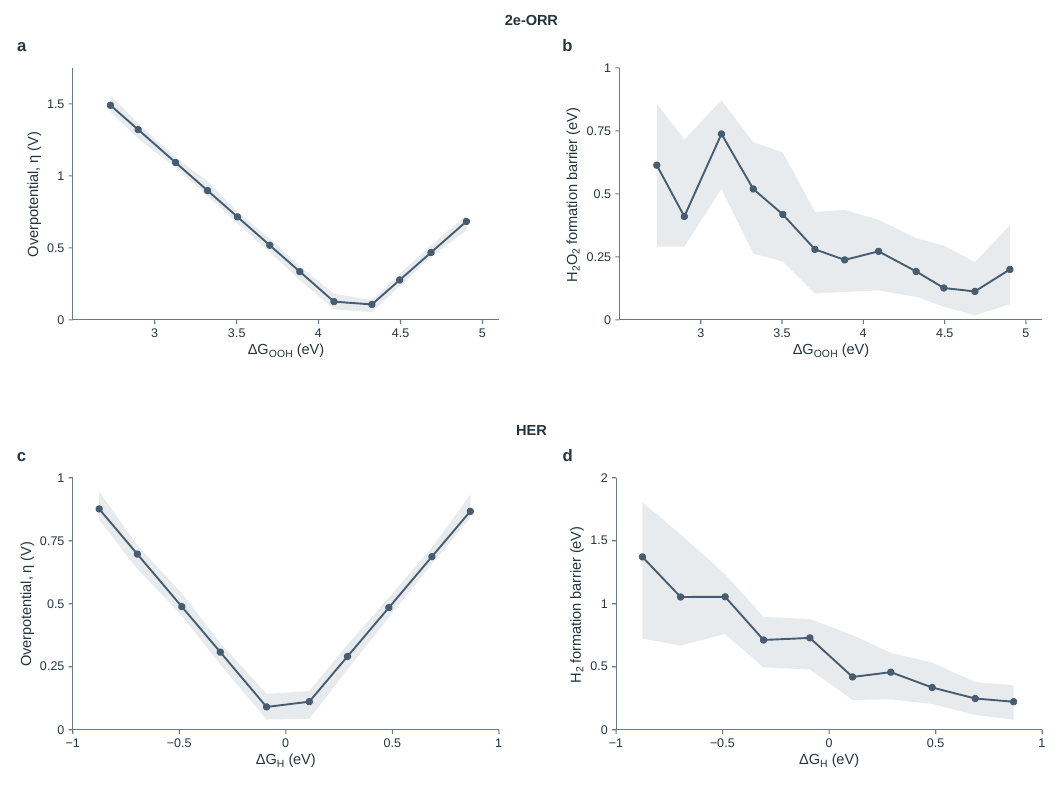}
\captionof{figure}{\textbf{Trends in thermodynamic overpotentials and kinetic barriers for 2e-ORR and HER.} All barriers were calculated by NEB with SevenNet-Omni, using ten images and a force threshold of 0.03~eV~\AA{}$^{-1}$. The initial state was the GMAE configuration of OOH* or H* with a co-adsorbed H*, and the final state placed the product on nearby sites. \textbf{a--d,} Overpotentials (\textbf{a,c}) and bond-formation barriers (\textbf{b,d}) on 500 training surfaces per reaction, randomly sampled from strong to weak binding. Points are medians in 0.2~eV bins of $\Delta G_{\mathrm{OOH}}$ (\textbf{a,b}) and $\Delta G_{\mathrm{H}}$ (\textbf{c,d}), and shaded regions span the 25th--75th percentiles. Barriers are transition-state energies relative to the initial state, estimated from the highest NEB image. The barriers are for OOH* + H* $\rightarrow$ H$_2$O$_2$* (\textbf{b}) and the Tafel step, H* + H* $\rightarrow$ H$_2$ (\textbf{d}).}
\end{center}\clearpage
\begin{center}
\includegraphics[width=180mm]{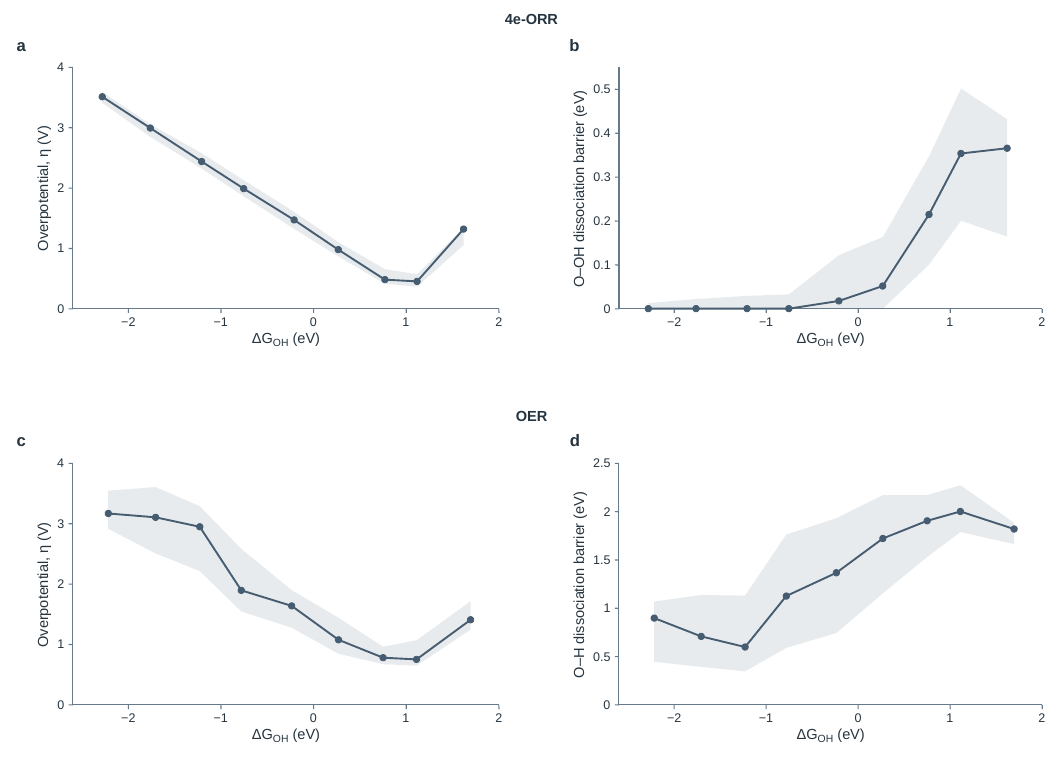}
\captionof{figure}{\textbf{Trends in thermodynamic overpotentials and kinetic barriers for 4e-ORR and OER.} All barriers were calculated by NEB with SevenNet-Omni, using ten images and a force threshold of 0.03~eV~\AA{}$^{-1}$. The initial state was the GMAE configuration of OOH* or OH*, and the final state placed the products on nearby sites. \textbf{a--d,} Overpotentials (\textbf{a,c}) and bond-cleavage barriers (\textbf{b,d}) on 500 training surfaces per reaction, randomly sampled from strong to weak binding. Points are medians in 0.5~eV bins of $\Delta G_{\mathrm{OH}}$, and shaded regions span the 25th--75th percentiles. Barriers are transition-state energies relative to the initial state, estimated from the highest NEB image.}
\end{center}\clearpage
\begin{center}
\includegraphics[width=180mm]{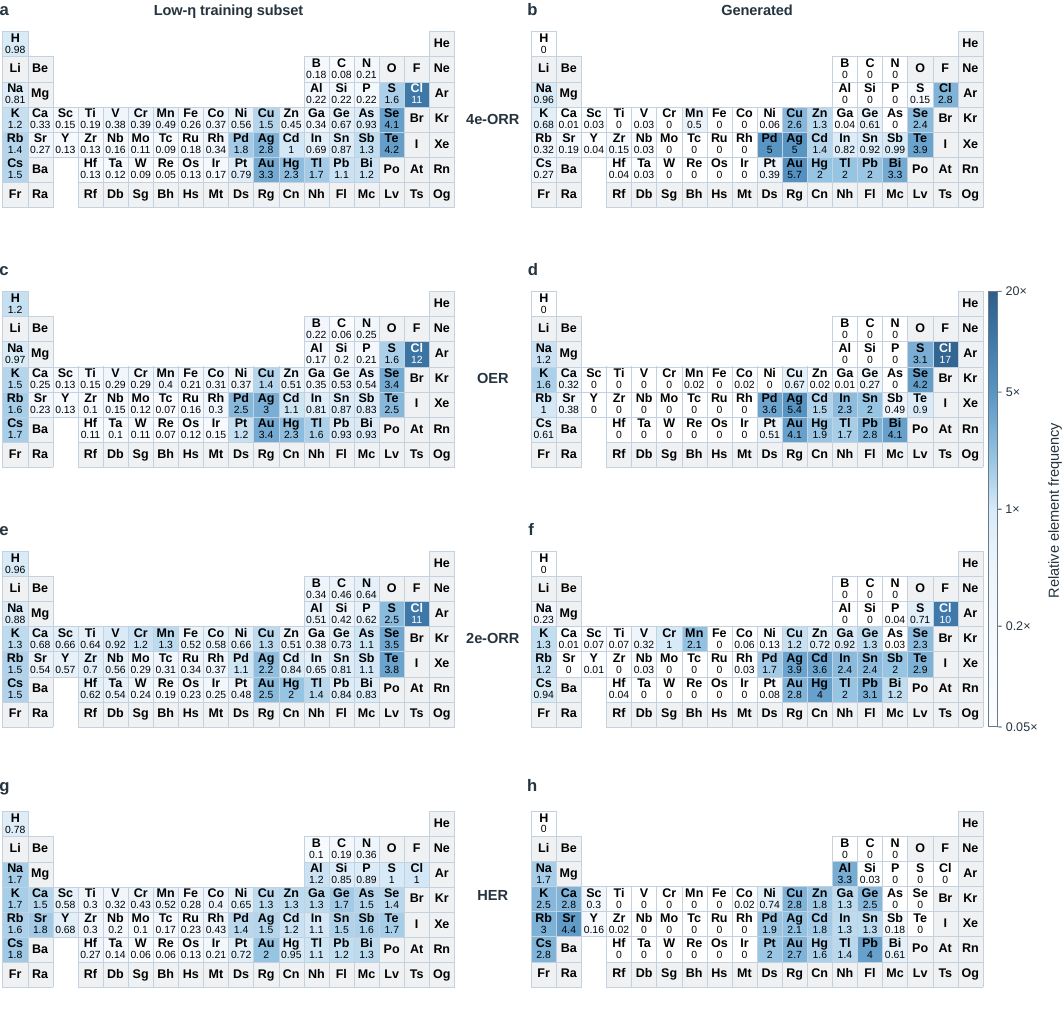}
\captionof{figure}{\textbf{Relative element frequencies in low-overpotential and generated surfaces.} Ratio of the percentage of surfaces that contain each element to the same percentage in the SCALAR dataset, for 4e-ORR (\textbf{a,b}), OER (\textbf{c,d}), 2e-ORR (\textbf{e,f}) and HER (\textbf{g,h}). \textbf{a,c,e,g,} Low-$\eta$ subsets of the SCALAR dataset, each holding the 5\% of surfaces with a defined $\eta$ that have the lowest $\eta$. \textbf{b,d,f,h,} 1,000 surfaces generated by reaction-tuned SCALAR for each reaction.}
\end{center}\clearpage
\begin{center}
\includegraphics[width=180mm]{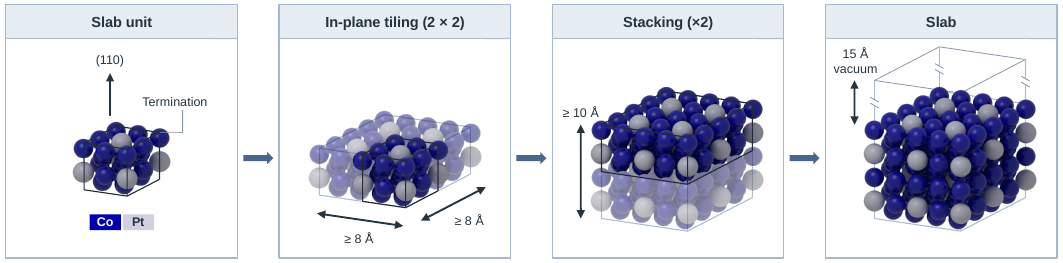}
\captionof{figure}{\textbf{Slab construction.} Conversion of a slab unit into the slab, shown for the Co$_7$Pt(110) surface. Lighter atoms mark the periodic copies added at each step.}
\end{center}\clearpage
\begin{center}
\includegraphics[width=180mm]{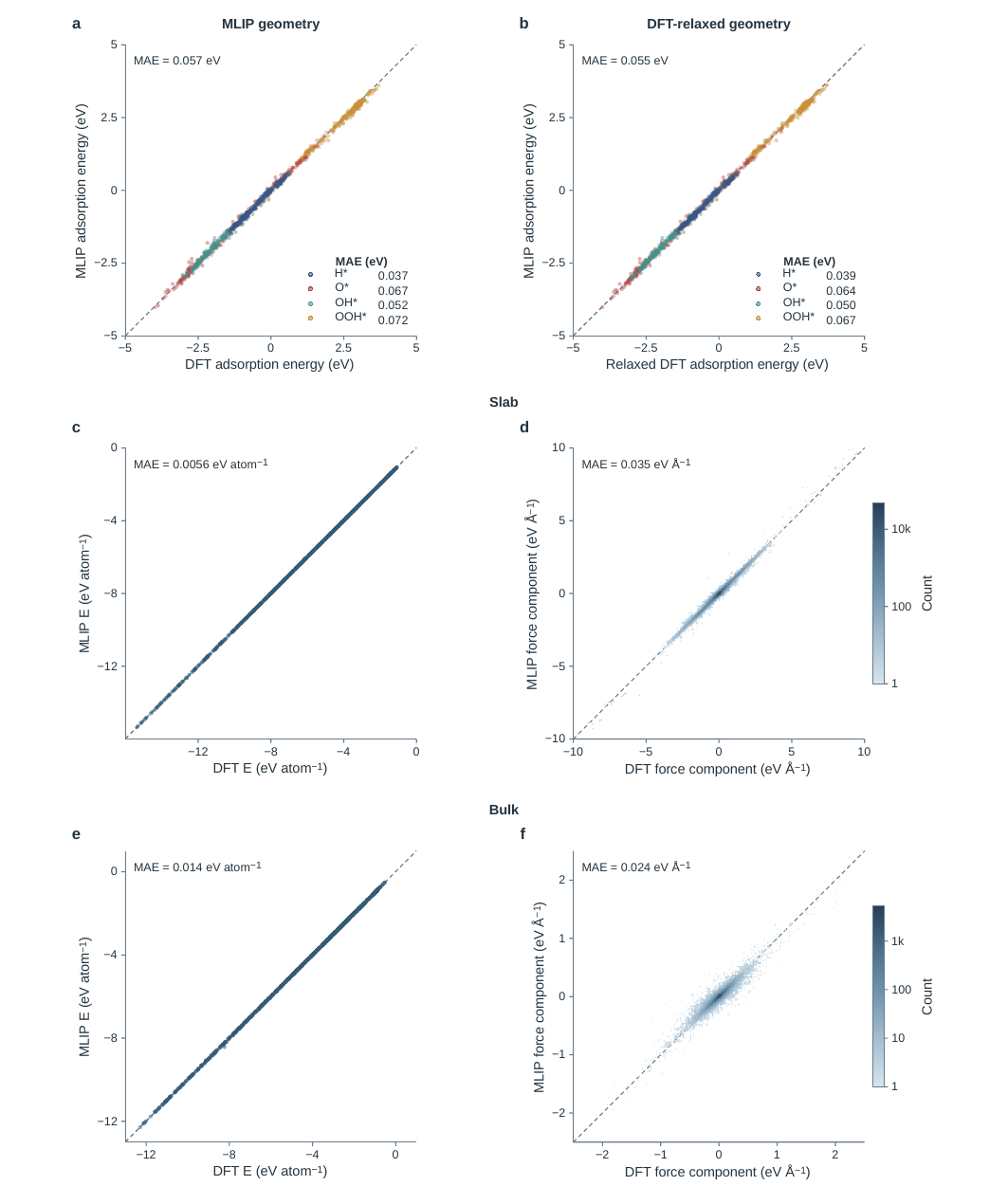}
\captionof{figure}{\textbf{MLIP validation for generated structures.} Comparison of SevenNet-Omni and DFT on surfaces generated by stability-tuned SCALAR without conditions. \textbf{a,} Adsorption energies of 1,000 surface--adsorbate pairs in their GMAE configurations (250 per adsorbate). \textbf{b,} Adsorption energies of 1,000 configurations that converged in further DFT relaxation, with DFT values after relaxation and MLIP values at the MLIP geometries. \textbf{c,d,} Total energies per atom (\textbf{c}) and atomic force components (\textbf{d}) of the adsorbed slabs in \textbf{a}. \textbf{e,f,} Total energies per atom (\textbf{e}) and atomic force components (\textbf{f}) of 1,000 generated slab units read as bulk crystals, calculated with the mpa channel. DFT energies in \textbf{e} were corrected for element-dependent offsets from the hull reference arising from differences in the VASP and PAW-potential versions and in DFT settings.}
\end{center}\clearpage
\begin{center}
\includegraphics[width=180mm]{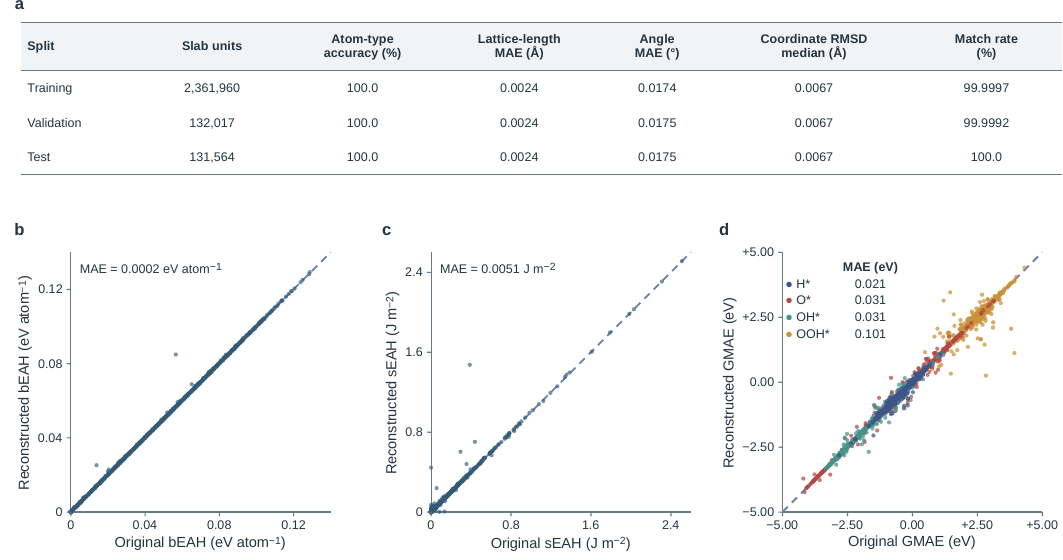}
\captionof{figure}{\textbf{VAE reconstruction.} \textbf{a,} Number of slab units and reconstruction accuracy of the VAE for the training, validation and test splits. \textbf{b--d,} bEAH (\textbf{b}), sEAH (\textbf{c}) and GMAEs (\textbf{d}) of 1,000 randomly selected test slab units against those of their reconstructions from posterior means.}
\end{center}\clearpage
\begin{center}
\includegraphics[width=180mm]{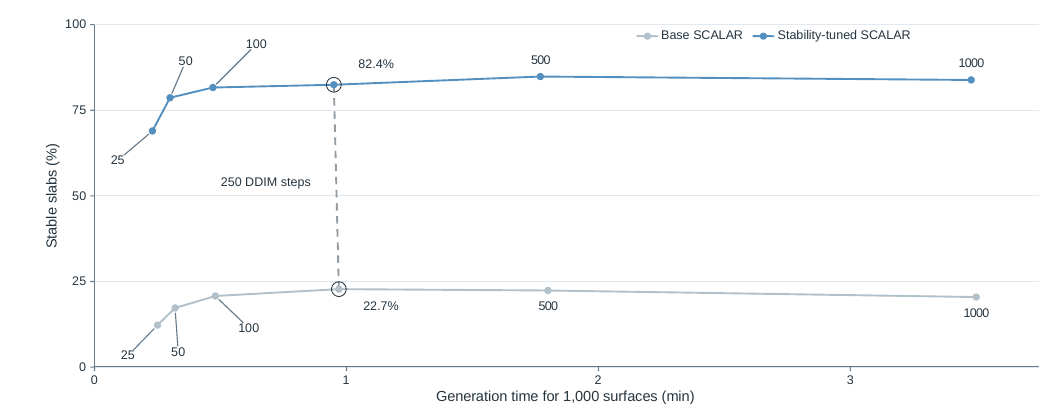}
\captionof{figure}{\textbf{DDIM sampling steps.} Percentage of stable slabs against the time to generate 1,000 surfaces on one GPU, including model loading, for unconditional generation with base SCALAR and stability-tuned SCALAR at 25 to 1,000 DDIM steps. Open circles mark the 250 steps used in this work.}
\end{center}\clearpage
\begin{center}
\includegraphics[width=180mm]{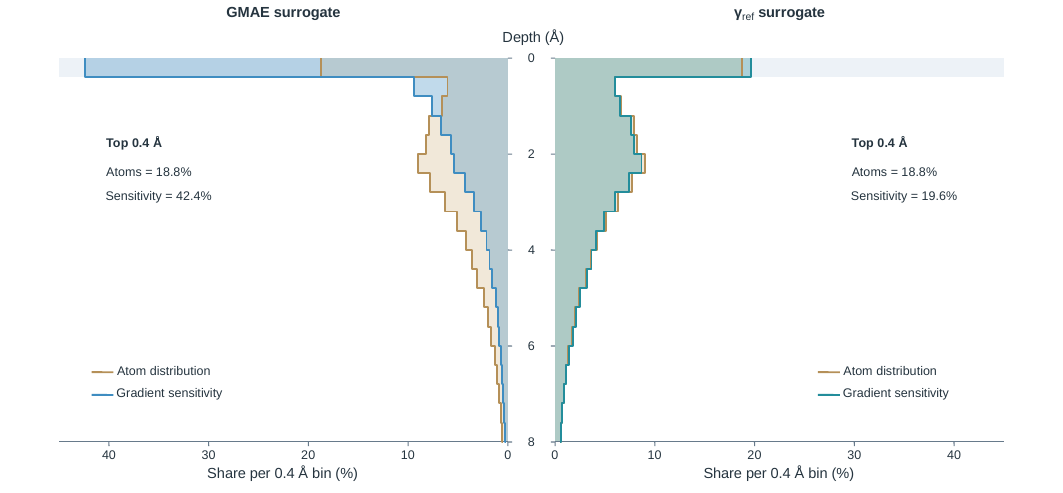}
\captionof{figure}{\textbf{Surrogate depth sensitivity.} Depth distributions of atoms and of gradient sensitivity for the GMAE (left) and $\gamma_{\mathrm{ref}}$ (right) surrogates over the test split, normalized within each slab unit. Depth is measured from the top of the slab unit, and gradient sensitivity is the magnitude of the gradient of the predictions with respect to the input features of each atom.}
\end{center}\clearpage

\section*{Supplementary Tables}

\begin{center}
\captionof{table}{\textbf{Baseline generators.} Generators compared in Fig.~3c,d, with the source of the 1,000 samples evaluated for each and the training dataset used as the novelty reference, with its number of bulk structures. Dashes mark values not specified for released samples.}
\includegraphics[width=180mm]{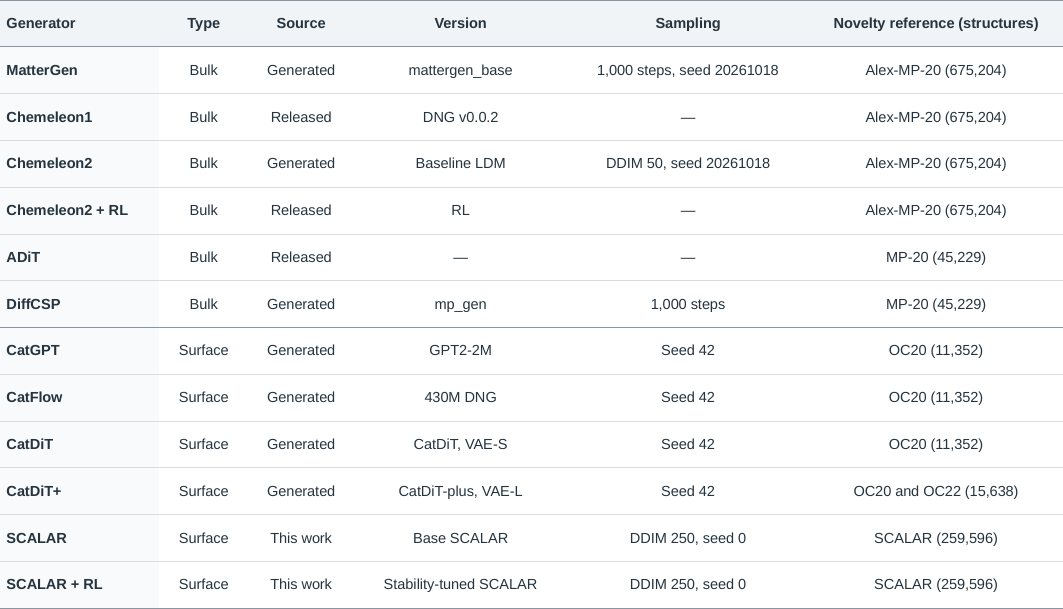}
\end{center}\clearpage
\begin{center}
\captionof{table}{\textbf{Training settings.} Architecture, optimization and compute settings of the VAE, base SCALAR, surrogates, reaction-specific fine-tuning and RL, with fine-tuning set sizes for HER, 2e-ORR, OER and 4e-ORR and samples per loop as groups $\times$ samples per group. The +200 loops column gives the last loops of the overpotential stage, with $\eta$ from MLIP relaxations of configurations at top, bridge and hollow sites. Wall times are per surrogate or ranges over runs. Dashes mark settings not used or not applicable.}
\includegraphics[width=180mm]{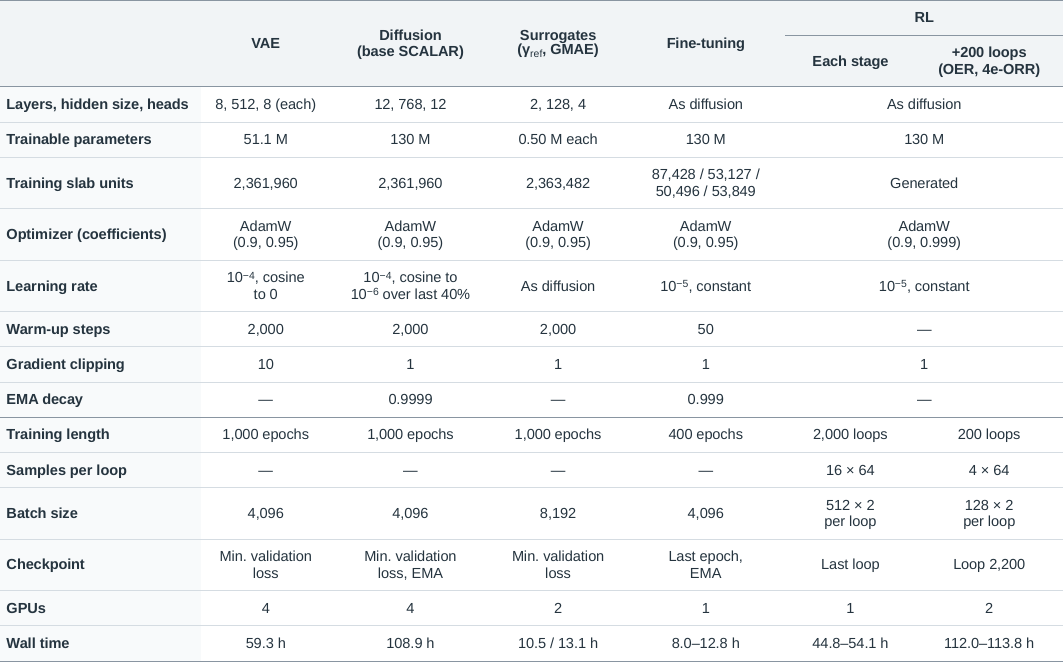}
\end{center}\clearpage